# Cross-Injection Dual Delay Oscillators as Rings of Active Resonators: Phase Noise, Sidemode Suppression and Implementation

Gazi M. Hasan[1], Afrin B. Anwar[1], Abhijit Banerjee[2] and Trevor J. Hall[1]

[1]University of Ottawa, Electronic Engineering & Computer Science, Advanced Research Complex, 25 Templeton St, Ottawa, Ontario, K1N 6N5, Canada

[2]Academy of Technology, Department of Electronics & Communications Engineering, Adisaptagram, Hooghly, West Bengal, 712121, India.

## Abstract

Cross-injection between two long-delay optoelectronic oscillators is investigated as a means of combining low near-carrier phase noise with strong sidemode suppression. A taxonomy distinguishing the number of independent oscillator states from the number of delay paths identifies the proposed architecture as an $\mathcal{O}_{2,2}$ cross-injection dual-delay dual-oscillator, distinct from the conventional $\mathcal{O}_{1,2}$ dual-delay single-oscillator. Under mutual injection locking, the component oscillators behave as active resonators connected in a ring, with their slightly different free spectral ranges providing Vernier mode localisation. A reduced phase-only model gives the equilibrium, locking range and locked frequency, while a linearized phase-noise model predicts the near-carrier noise and sidemode structure. Nonlinear complex-envelope simulations confirm the analytical predictions and, under controlled similar-delay conditions, show approximately $100\ \mathrm{dB}$ sidemode suppression and a $2\ \mathrm{ms}$ initial transient for the $\mathcal{O}_{2,2}$ example, compared with approximately $70\ \mathrm{dB}$ and $200\ \mathrm{ms}$ for the $\mathcal{O}_{1,1}$ reference. A practical RF-photonic implementation is developed using a shared long-fibre delay, a short differential fibre section and a reciprocal fused-fibre cross-injection coupler. Four-port measurements demonstrate broadband coupling close to the design injection ratio, optical excess loss below $0.15\ \mathrm{dB}$, and negligible common cross-path phase bias. The results establish a route to long-delay oscillators combining Vernier mode selection with favourable near-carrier phase-noise performance.

## 1. Introduction

### 1.1. Motivation: phase noise & sidemode suppression

Long-delay optoelectronic oscillators (OEOs) can generate spectrally pure microwave signals because the large group delay of the feedback loop provides strong suppression of near-carrier phase fluctuations. Increasing the delay, however, reduces the free spectral range (FSR), producing a dense comb of longitudinal modes within the passband of the radio-frequency (RF) filter. Consequently, the long delay that improves near-carrier phase noise also increases the difficulty of selecting a single oscillation mode and suppressing competing sidemodes.

This phase-noise/mode-selection trade-off has motivated OEO architectures employing multiple delays, additional filtering, injection locking, self-injection, or resonator-assisted mode selection. Of particular relevance are dual-delay systems, although the presence of two delay paths does not uniquely define the oscillator architecture. A dual-delay single-oscillator $\mathcal{O}_{1,2}$ contains one oscillator state, whereas the cross-injection dual-delay dual-oscillator $\mathcal{O}_{2,2}$ considered here retains two mutually coupled oscillator states.

### 1.2. Existing architectures & previous cross-injection work

Dual-delay OEOs are commonly implemented as a single oscillator containing two delayed-feedback paths [1,2]. Depending on their delay ratio and weighting, interference between the paths can enhance sidemode suppression while retaining the phase-noise benefit of a long delay. In the terminology introduced in Section 2, these systems belong to the $\mathcal{O}_{1,2}$ class because they contain two delay paths but only one independent oscillator state.

Cross-injection between two OEOs provides a different architecture. Previous dual-oscillator implementations have employed strongly disparate delays, such that the shorter-delay oscillator provides a comparatively broad active-resonator response containing several resonances of the longer-delay oscillator [3-7]. The $\mathcal{O}_{2,2}$ architecture considered here instead employs two similar but distinct long delays and retains two mutually coupled oscillator states. Each oscillator consequently provides a narrow active-resonator comb, with the different free spectral ranges providing Vernier localisation where resonances centred on the two natural-frequency combs approach sufficiently closely for their locking ranges to overlap.

## 1.3. Active-resonator interpretation & contributions

The central idea developed in this paper is that an injection-locked delay oscillator may be viewed as an *active resonator*. Its steep on-resonance phase slope is analogous to that of an ultra-high-$Q$ passive resonator, although the two have markedly different group-delay responses. The $\mathcal{O}_{2,2}$ cross-injection dual oscillator may then be understood as a *ring of active resonators*, for which locking requires simultaneous phase closure of the two component oscillators and their outer coupling ring. This representation provides a physically intuitive description of mode selection, frequency locking, phase-noise reduction and sidemode suppression.

The active-resonator interpretation also exposes the principal implementation challenges. The narrow locking ranges require close coincidence of a selected pair of natural resonances, while common cross-path phase bias reduces the locking range and pulls the oscillation away from the preferred zero-detuning operating point. These requirements motivate an RF-photonic implementation based on a shared long-fibre delay, a short differential fibre section and a reciprocal fused-fibre cross-injection coupler.

The principal contributions of the present work are threefold:

1. *An active-resonator framework for cross-injection delay oscillators is developed.* Distinguishing oscillator-state dimension from the number of delay paths leads to the $\mathcal{O}_{N,M}$ notation used to separate the $\mathcal{O}_{2,2}$ cross-injection dual oscillator from the $\mathcal{O}_{1,2}$ dual-delay single oscillator. Under mutual injection locking, the two component oscillators of $\mathcal{O}_{2,2}$ become active resonators connected through an outer coupling ring, providing a unified description of equilibrium locking and Vernier mode localisation.

2. *Analytical models of equilibrium, phase noise and sidemode suppression are derived and validated by nonlinear complex-envelope simulation.* The reduced phase theory gives the exact equilibrium condition and weak-injection locking range, while the linearized phase-noise model separates the roles of the component active resonators and outer-ring resonance. Under controlled similar-delay conditions, the simulations reproduce the predicted near-carrier behaviour and show substantially stronger sidemode suppression and faster establishment of the selected mode for $\mathcal{O}_{2,2}$.

3. *A practical RF-photonic implementation is developed, and its cross-injection subsystem is experimentally characterised.* A shared long-fibre delay converts most environmental drift into common-mode drift, while a short differential fibre section establishes the Vernier delay difference. Four-port measurements of a reciprocal fused-fibre coupler demonstrate injection ratios close to the design value, low excess loss and negligible common cross-path phase bias.

## 1.4. Paper organisation

The remainder of the paper is organised as follows. Section 2 introduces the oscillator taxonomy and architectures. Section 3 develops the reduced phase model and locking relations, and Section 4 the active-resonator interpretation. Section 5 treats phase noise and sidemode suppression. Section 6 develops the shared-fibre RF-photonic implementation and characterises its cross-injection coupler. Section 7 presents nonlinear simulations comparing the $\mathcal{O}_{1,1}$, $\mathcal{O}_{1,2}$ and $\mathcal{O}_{2,2}$ architectures, and Section 8 summarises the conclusions. Supporting derivations are given in the appendices.

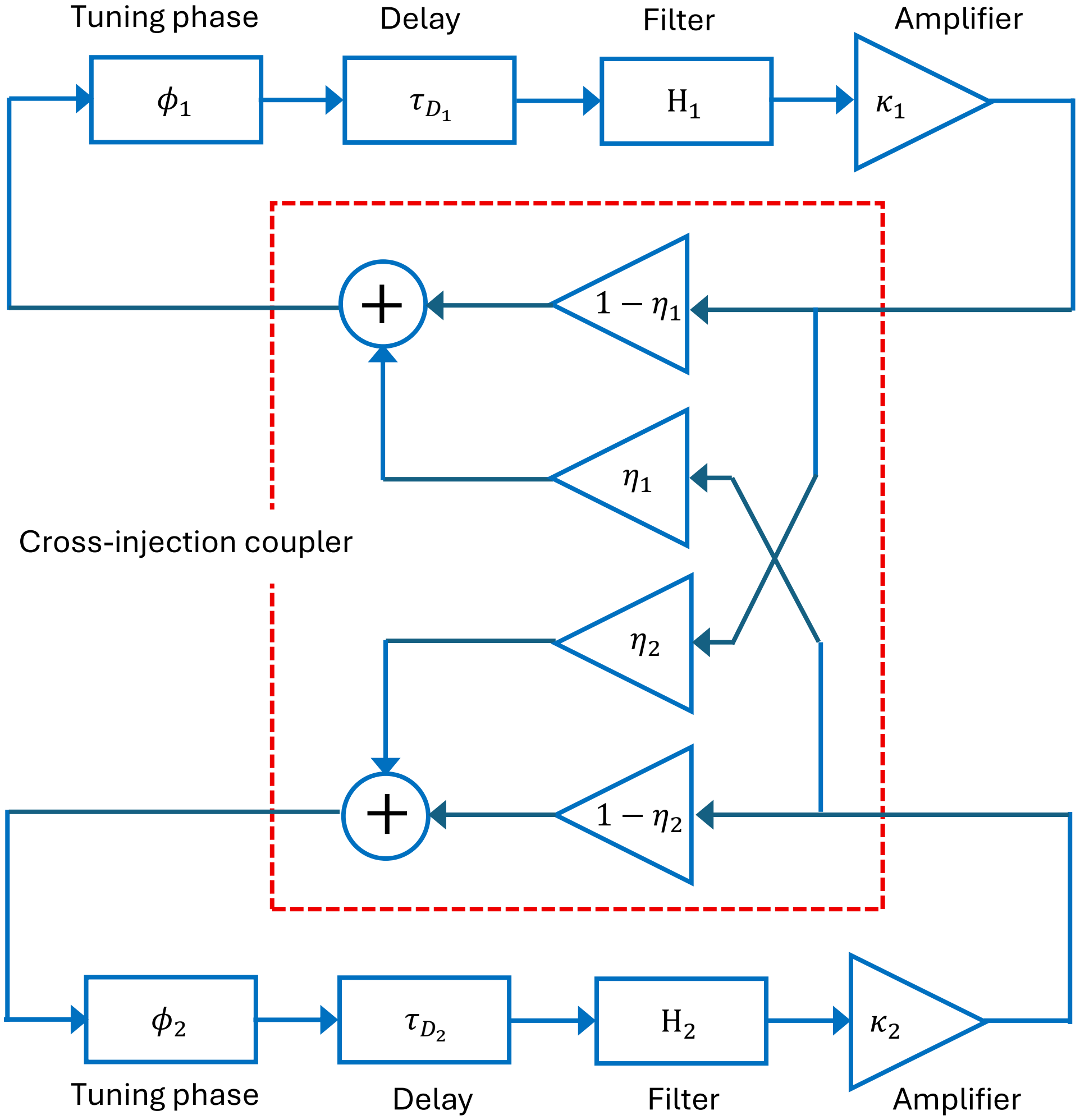

*Figure 1. Cross-injection dual oscillator $\mathcal{O}_{2,2}$. Two single-delay oscillators are interconnected by a four-port cross-injection coupler. Oscillator $j$ contains tuning phase $\phi_j$, delay $\tau_{D_j}$, band-limiting filter $H_j(\omega)$, and sustaining amplifier with large-signal gain $\kappa_j$. The normalised real positive coupler weights $\eta_1, \eta_2 \in [0, 1]$ determine the through-path and cross-injection contributions.*

# 2. Oscillator Taxonomy & Architectures

## 2.1. Oscillator taxonomy

The number of independent oscillator states is distinguished from the number of distinct delay paths by the notation $\mathcal{O}_{N,M}$, where $N$ and $M$ denote these quantities, respectively. Thus, a conventional single-delay single oscillator is denoted $O_{1,1}$, a dual-delay single oscillator $O_{1,2}$, and the cross-injection dual-delay dual oscillator considered here $O_{2,2}$. Systems having the same number of delay paths need not have the same state dimension or dynamical structure.

| Architecture | Classification |
| --- | --- |
| Single-delay single oscillator | $\mathcal{O}_{1,1}$ |
| Dual-delay single oscillator | $\mathcal{O}_{1,2}$ |
| Cross-injection dual oscillator | $\mathcal{O}_{2,2}$ |

*Table 1. Classification of the delay-oscillator architectures considered in this work.*

The notation $\mathcal{O}_{N,M}$ is intended only as a compact classification sufficient to distinguish the oscillator architectures considered here; it does not constitute a complete taxonomy of general networks of coupled delay oscillators, for which the connectivity between oscillator states and delay paths must also be specified.

## 2.2. Cross-injection dual oscillator: $\mathcal{O}_{2,2}$

Figure 1 shows two single-delay oscillators interconnected by a four-port cross-injection coupler. Its through-paths close the sustaining loops, while its cross-paths inject a fraction of each oscillator output into the other. In an OEO implementation, the delays are provided by RF-photonic links containing an optical source, electro-optic modulator, fibre delay and photoreceiver.

For the idealised architecture of Figure 1, the real positive coupler weights $\eta_1$ and $\eta_2$ are related to the oscillator injection ratios by:

$$\eta_1 = \rho_1/(1 + \rho_1) \quad ; \quad \eta_2 = \rho_2/(1 + \rho_2)$$

*Equation 1*

Cross-path phase bias is introduced in Section 3. The general normalisation of a nonideal four-port coupler and its invariants is developed in Appendix D.

## 2.3. Active-resonator interpretation

Figure 2 redraws $\mathcal{O}_{2,2}$ to expose its active-resonator structure. Under mutual injection locking, the component oscillators act as active resonators centred on their respective natural-frequency combs and are connected in series by the cross-injection paths. A locked equilibrium therefore requires phase closure of both component loops and of the outer ring.

The individual active resonators provide narrow locking intervals, while the outer-ring condition couples their phase responses. For distinct delays, their resonance combs have different free spectral ranges, so only selected near-coincident resonance pairs can support mutual locking. The resulting Vernier mode-selection mechanism is developed quantitatively in Sections 3 and 4.

Setting either cross-injection weight to zero opens the outer ring and gives a master-slave pair; setting both to zero leaves two independent $\mathcal{O}_{1,1}$ oscillators. The qualitatively different rank-one reduction to $\mathcal{O}_{1,2}$ is considered in Section 2.4.

## 2.4. Dual-delay single-oscillator: $\mathcal{O}_{1,2}$

A qualitatively different reduction occurs when the cross-injection coupling matrix becomes rank one. For the real normalised weights of Equation 1, this requires:

$$\eta_1 + \eta_2 = 1$$

*Equation 2*

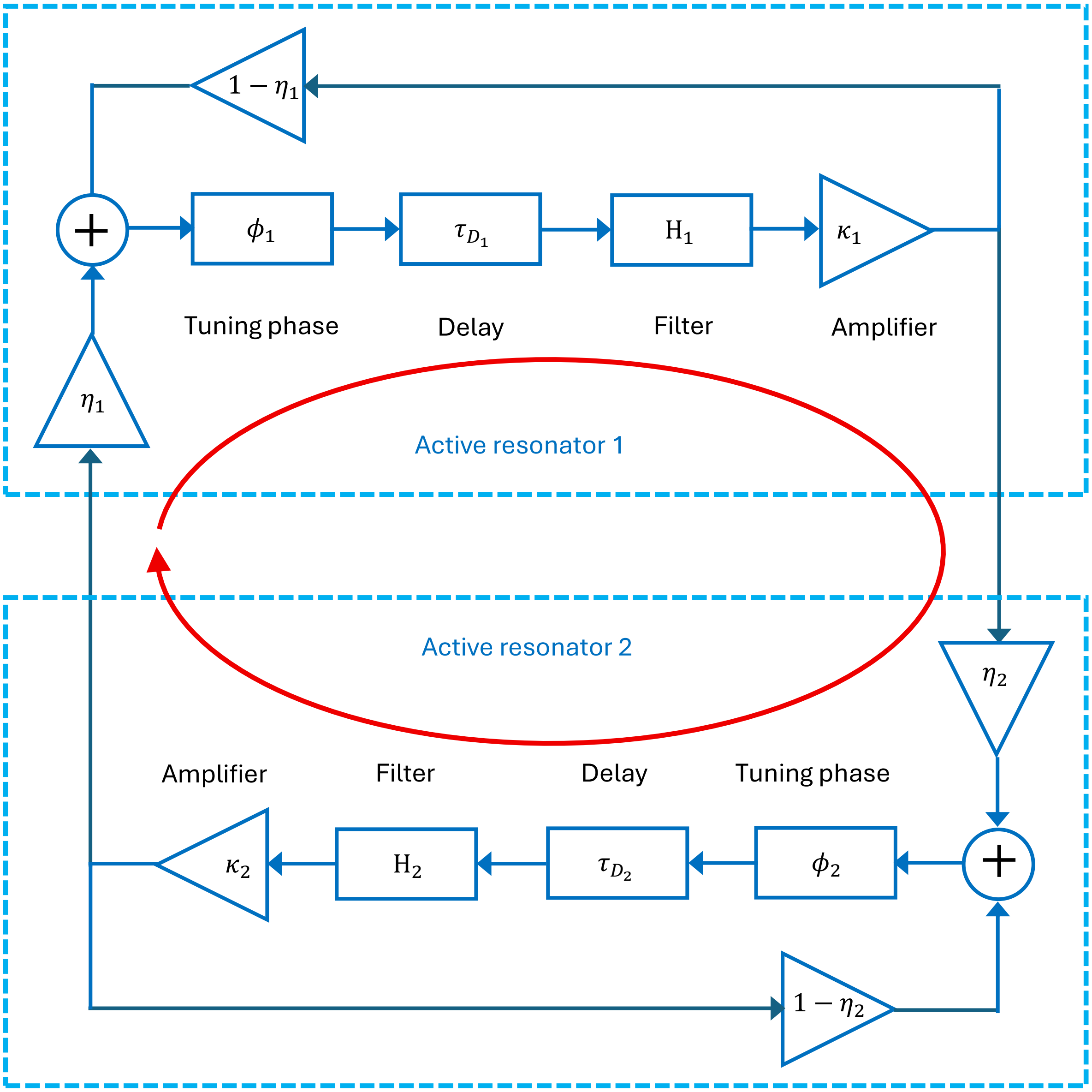

*Figure 2. Active-resonator representation of the $\mathcal{O}_{2,2}$ cross-injection dual oscillator of Figure 1. Under mutual injection locking, the component oscillators act as active resonators connected by the cross-injection paths to form an outer ring. A locked equilibrium requires phase closure of both component loops and of the outer ring.*

The two coupler outputs are then identical weighted superpositions, allowing the corresponding nodes in Figure 3 to be identified and the two-dimensional oscillator state to collapse to one dimension. Matched filters and sustaining amplifiers may consequently be replaced by a common filter and amplifier between the weighted combiner and subsequent fanout. The resulting architecture is the $\mathcal{O}_{1,2}$ dual-delay single oscillator; its formal rank-one reduction is given in Appendix D.

Figure 4 shows two equivalent partitions of this architecture. Either delay path may form the injection-locked oscillator subsystem, leaving the other as passive delayed feedback. Each partition therefore contains one active resonator and one passive delay path, rather than the two-active-resonator ring of $\mathcal{O}_{2,2}$. The choice of partition changes the convenient definition of the oscillator and injected signal but not the physical circuit or its one-dimensional oscillator state.

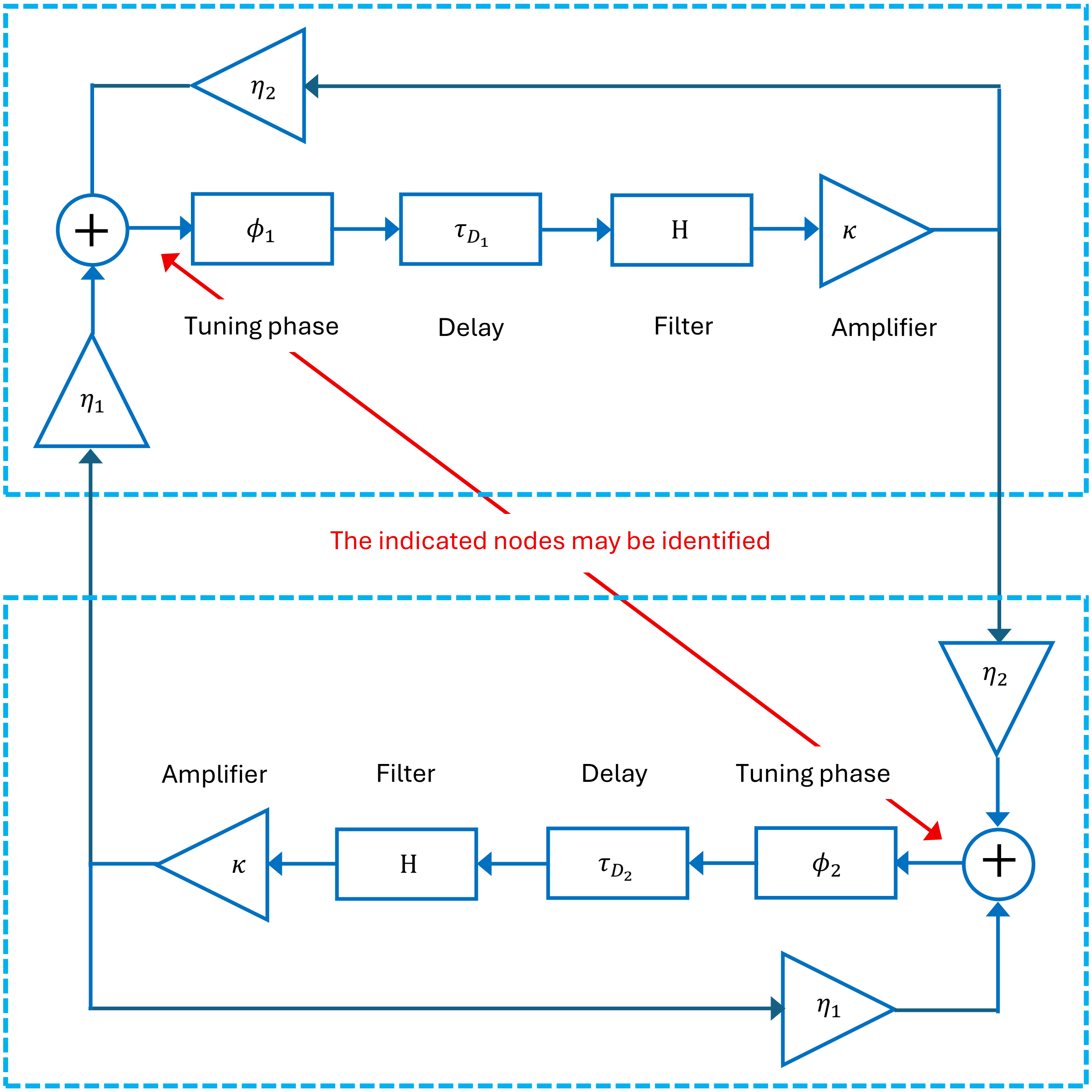

*Figure 3. Rank-one reduction of $\mathcal{O}_{2,2}$ for $\eta_1 + \eta_2 = 1$. The indicated nodes carry identical weighted superpositions and may therefore be identified, reducing the oscillator-state dimension from two to one. Matched filtering and amplification may then be placed in the common path, yielding the $\mathcal{O}_{1,2}$ dual-delay single oscillator of Figure 4.*

The two delayed paths of $\mathcal{O}_{1,2}$ form a two-tap transversal filter. Strongly disparate delays can provide useful sidemode discrimination, as in conventional dual-loop OEOs. For the similar long delays considered here, however, the small differential delay causes the interferometric transmission to vary only slowly across the dense oscillator-mode comb. Mode selectivity therefore weakens as the delays approach equality; for $\tau_{D_1} = \tau_{D_2}$, the paths become equivalent and $\mathcal{O}_{1,2}$ reduces to $\mathcal{O}_{1,1}$. In $\mathcal{O}_{2,2}$, by contrast, the distinct long delays define two narrow active-resonator combs whose different free spectral ranges provide Vernier localisation. This comparison is developed quantitatively in Section 4.

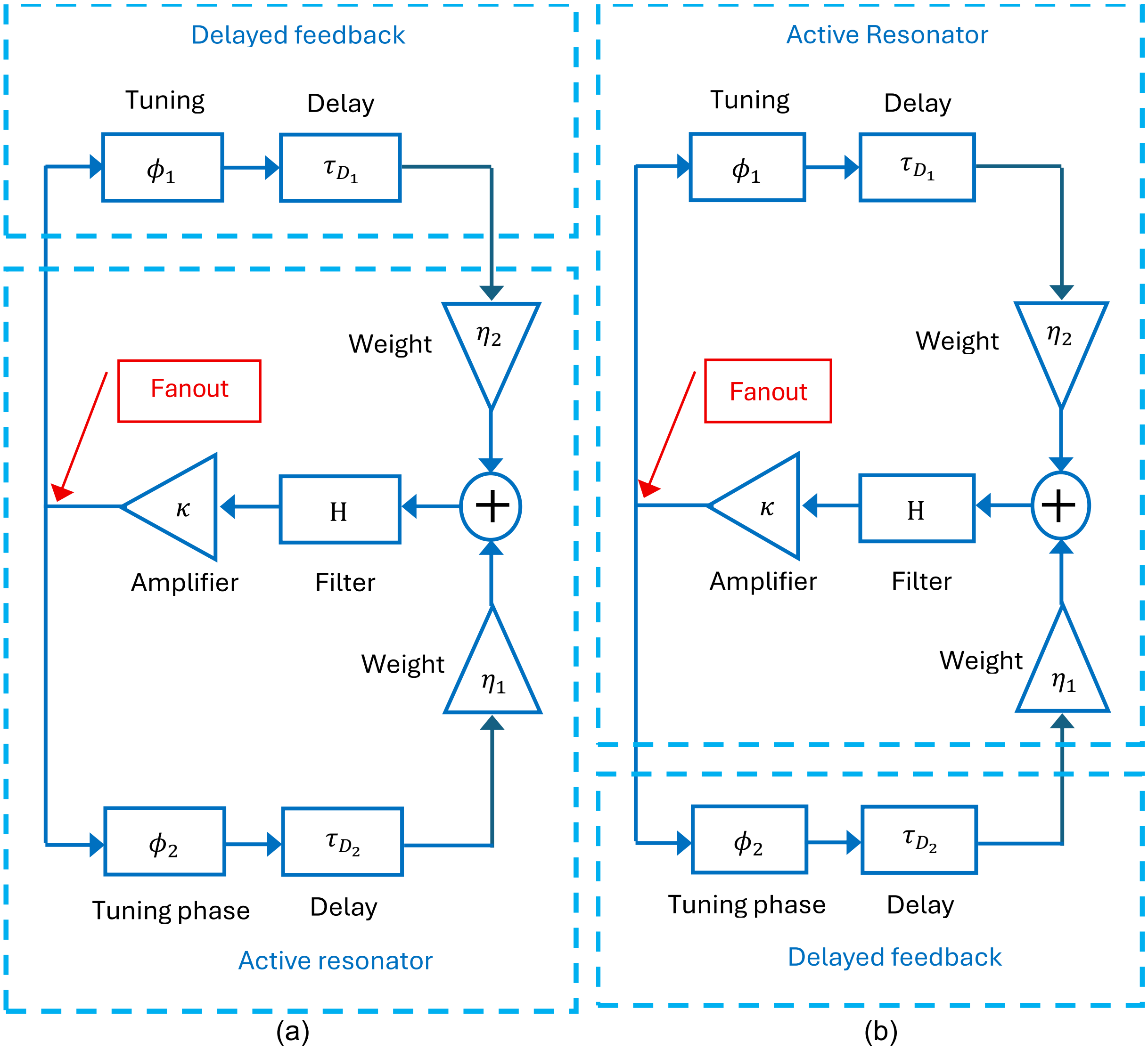

*Figure 4. Equivalent partitions of the $\mathcal{O}_{1,2}$ dual-delay single-oscillator. Either delay path may form the injection-locked oscillator subsystem, leaving the other as passive delayed feedback. Both partitions contain one active resonator and one passive delay path, in contrast with the two-active-resonator ring of $\mathcal{O}_{2,2}$ in Figure 2.*

# 3. Reduced phase-only model

## 3.1. Dynamical system equations

The reduced phase-only theory of an externally injected time-delay oscillator [8-10] is extended here to $\mathcal{O}_{2,2}$. Because each oscillator injects the other, the model comprises two coupled delay-differential equations, derived in Appendix A:

$$\tau_{R_1}\frac{d\theta_1}{dt} + \theta_1 = D_{\tau_{D_1}}(\phi_1 + \psi(\theta_2 + \xi_1 - \theta_1, \rho_1) + \theta_1) \quad \text{mod } 2\pi$$

$$\tau_{R_2}\frac{d\theta_2}{dt} + \theta_2 = D_{\tau_{D_2}}(\phi_2 + \psi(\theta_1 + \xi_2 - \theta_2, \rho_2) + \theta_2) \quad \text{mod } 2\pi$$

*Equation 3*

Here, $\theta_j$, $\phi_j$, $\rho_j$, $\tau_{D_j}$ and $\tau_{R_j}$ denote, respectively, the output phase, tuning phase, injection ratio, delay-line delay and on-resonance filter group delay of oscillator $j = 1,2$. The delay operator and injection-induced phase shift are:

$$(D_\tau f)(t) = f(t - \tau)$$

*Equation 4*

and:

$$\psi(\theta, \rho) = \tan^{-1}(\rho \sin(\theta)/(1 + \rho \cos(\theta)))$$

*Equation 5*

where the arctangent is evaluated in the four-quadrant sense. The phase biases $\xi_1$ and $\xi_2$ correspond to injection from oscillator 2 to oscillator 1 and from oscillator 1 to oscillator 2, respectively.

For long delay lines, $\tau_{D1}, \tau_{D2} \gg \tau_{R1}, \tau_{R2}$, and spectra lying well within the filter passbands, each filter contributes principally its on-resonance group delay. The dynamics may then be approximated by the delay-difference equations:

$$\theta_1 = D_{\tau_1}(\phi_1 + \psi(\theta_2 + \xi_1 - \theta_1, \rho_1) + \theta_1) \quad \text{mod } 2\pi$$

$$\theta_2 = D_{\tau_2}(\phi_2 + \psi(\theta_1 + \xi_2 - \theta_2, \rho_2) + \theta_2) \quad \text{mod } 2\pi$$

*Equation 6*

where $\tau_1 = \tau_{D_1} + \tau_{R_1}$, $\tau_2 = \tau_{D_2} + \tau_{R_2}$.

Except in the phase-noise analysis, where the finite-bandwidth delay-differential model is retained, the delay-difference equations provide the basis for the equilibrium and locking analysis. In the infinite-bandwidth limit, $\tau_{R1} = \tau_{R2} = 0$, the complex-envelope model reduces directly to this phase-only form without invoking the Leeson approximation. The model also describes unlocked and mode-locked phase dynamics, including $2\pi$ phase kinks [10], although rapid finite-bandwidth dynamics such as kink decay require the complex-envelope model [9,10].

## 3.2. Equilibrium solutions

Without cross-injection, oscillator $j$ supports the natural-frequency comb:

$$\Omega_j = \left\{\omega_{j,p} \,\middle|\, \omega_{j,p} = (\phi_j + 2p\pi)/\tau_j \;\; \forall p \in \mathbb{Z} \right\} \quad j = 1,2$$

*Equation 7*

Let $\omega_1 \in \Omega_1$ and $\omega_2 \in \Omega_2$ denote a selected pair of longitudinal modes, indexed by $p$ and $q$, respectively. In a locked equilibrium, both oscillators operate at a common angular frequency $\omega$ with constant relative phase:

$$\theta_1(t) = \omega t + \theta_{10} \quad , \quad \theta_2(t) = \omega t + \theta_{20}$$

*Equation 8*

with the constant phase difference

$$\vartheta = \theta_{20} - \theta_{10}$$

*Equation 9*

Substitution into the coupled delay-difference equations gives:

$$\begin{aligned} \chi_1(\omega) = \psi(\xi_1 + \vartheta; \rho_1) \quad ; \quad \chi_1(\omega) = (\omega - \omega_1)\tau_1 \\ \chi_2(\omega) = \psi(\xi_2 - \vartheta; \rho_2) \quad ; \quad \chi_2(\omega) = (\omega - \omega_2)\tau_2 \end{aligned}$$

*Equation 10*

For the selected pair $(\omega_1, \omega_2)$, the equilibrium problem is therefore to determine the common locked frequency $\omega$ and relative phase $\vartheta$ satisfying Equation 10.

## 3.3. Locking range & equilibrium frequency

A locked equilibrium exists only if mutual injection can accommodate the detuning of the selected natural-frequency pair. Eliminating $\omega$ from Equation 10 gives:

$$(\omega_2 - \omega_1)\sqrt{\tau_1 \tau_2} = \left(\sqrt{\tau_2/\tau_1}\right) \chi_1(\omega) - \left(\sqrt{\tau_1/\tau_2}\right) \chi_2(\omega)$$

*Equation 11*

and hence the exact scalar equilibrium condition:

$$(\omega_2 - \omega_1)\sqrt{\tau_1 \tau_2} = \left(\sqrt{\tau_2/\tau_1}\right) \psi(\xi_1 + \vartheta; \rho_1) - \left(\sqrt{\tau_1/\tau_2}\right) \psi(\xi_2 - \vartheta; \rho_2)$$

*Equation 12*

The selected pair supports a locked equilibrium if and only if Equation 12 admits a solution for $\vartheta$.

Equilibrium existence depends only on the common cross-injection phase bias:

$$\xi = (\xi_1 + \xi_2)/2$$

*Equation 13*

Introducing the shifted relative phase:

$$\vartheta = \vartheta_0 - (\xi_1 - \xi_2)/2$$

*Equation 14*

transforms Equation 12 to:

$$(\omega_2 - \omega_1)\sqrt{\tau_1 \tau_2} = \left(\sqrt{\tau_2/\tau_1}\right) \psi(\xi + \vartheta_0; \rho_1) - \left(\sqrt{\tau_1/\tau_2}\right) \psi(\xi - \vartheta_0; \rho_2)$$

*Equation 15*

Thus, $\xi$ governs equilibrium existence and locking range, whereas the differential phase bias $(\xi_1 - \xi_2)/2$ is absorbed into $\vartheta$.

For weak injection, $\rho_1, \rho_2 \ll 1$, Equation 15 gives the approximation derived in Appendix B:

$$(\omega_2 - \omega_1)\sqrt{\tau_1 \tau_2} = R \sin(\vartheta_0 + \zeta)$$

*Equation 16*

where $R$ and $\zeta$ are defined by:

$$R = \sqrt{\left(\frac{\tau_2}{\tau_1}\rho_1^2 + \frac{\tau_1}{\tau_2}\rho_2^2\right) + 2\rho_1\rho_2 \cos(2\xi)} \quad ; \quad \tan(\zeta) = \left(\frac{\tau_2\rho_1 - \tau_1\rho_2}{\tau_2\rho_1 + \tau_1\rho_2}\right) \tan(\xi)$$

*Equation 17*

Since $-1 \leq \sin(\vartheta_0 + \zeta) \leq 1$, the locking condition is:

$$(\omega_2 - \omega_1)\sqrt{\tau_1 \tau_2} \in [-R, R]$$

*Equation 18*

A selected natural-frequency pair can therefore lock only when its detuning lies within this interval.

## 3.4. Locked oscillation frequency

For zero common cross-injection phase bias, $\xi = 0$, and symmetric injection, $\rho_1 = \rho_2 = \rho$, the injection-induced phase shifts in Equation 10 are equal and opposite. Eliminating them gives:

$$\omega = \omega_1 \frac{\tau_1}{\tau_1 + \tau_2} + \omega_2 \frac{\tau_2}{\tau_1 + \tau_2}$$

*Equation 19*

The locked frequency is therefore the delay-weighted mean of the selected natural frequencies.

More generally, for $\rho_1, \rho_2 \ll 1$, Equation 10 gives:

$$\omega = \left( \frac{\tau_1 \rho_2}{\tau_1 \rho_2 + \tau_2 \rho_1} \right) \omega_1 + \left( \frac{\tau_2 \rho_1}{\tau_1 \rho_2 + \tau_2 \rho_1} \right) \omega_2 + \frac{2 \rho_1 \rho_2}{(\tau_1 \rho_2 + \tau_2 \rho_1)} \sin(\xi) \cos(\vartheta_0)$$

*Equation 20*

where $\vartheta_0$ is determined by Equation 16. The first two terms give a weighted interpolation between $\omega_1$ and $\omega_2$, while the third describes frequency pulling by the common phase bias $\xi$.

# 4. Active resonator theory

## 4.1. Injection-locked oscillator as an active resonator

An injection-locked time-delay oscillator may be viewed as a regenerative amplifier with delayed feedback. Saturation regulates its oscillation amplitude and, without injection, establishes the unity loop gain required for free oscillation. Under injection, constructive combination of the injected and regenerated signals reduces the saturated gain required to maintain that amplitude, thereby suppressing the homogeneous free-oscillation component and capturing the oscillator to the driven solution. The equilibrium phase adjusts so that the two signals combine vectorially to reproduce the saturated output. Once locked, the oscillator therefore behaves as an active resonator whose resonant frequencies are the natural frequencies of the free oscillator.

Equation 10 may be written as:

$$\xi_1 + \vartheta = \psi^{-1}(\chi_1(\omega); \rho_1) \quad ; \quad \xi_2 - \vartheta = \psi^{-1}(\chi_2(\omega); \rho_2)$$

*Equation 21*

Eliminating $\vartheta$ gives the exact scalar condition:

$$\xi_1 - \psi^{-1}(\chi_1(\omega); \rho_1) + \xi_2 - \psi^{-1}(\chi_2(\omega); \rho_2) = 0 \bmod 2\pi$$

*Equation 22*

which is the Barkhausen phase condition for the outer ring formed by the two active resonators. Injection locking converts each component oscillator into a selective active resonator, while system equilibrium requires phase closure around their coupling ring. Equation 22 also shows that equilibrium existence depends only on the common cross-injection phase bias $\xi_1 + \xi_2 = 2\xi$; the distinct resonance combs provide Vernier localisation.

## 4.2. Active resonator phase & group-delay response

For an equilibrium state, the phase response of an injection-locked time-delay oscillator, viewed as an active resonator, is given by:

$$\vartheta = \psi^{-1}(\chi; \rho) = \chi + \sin^{-1}(\sin(\chi)/\rho) \quad ; \quad \chi = (\omega - \omega_0)\tau$$

*Equation 23*

where $\omega$ is the injected frequency, $\omega_0$ a natural frequency of the free oscillator and hence an active-resonator frequency, and $\tau$ the round-trip group delay.

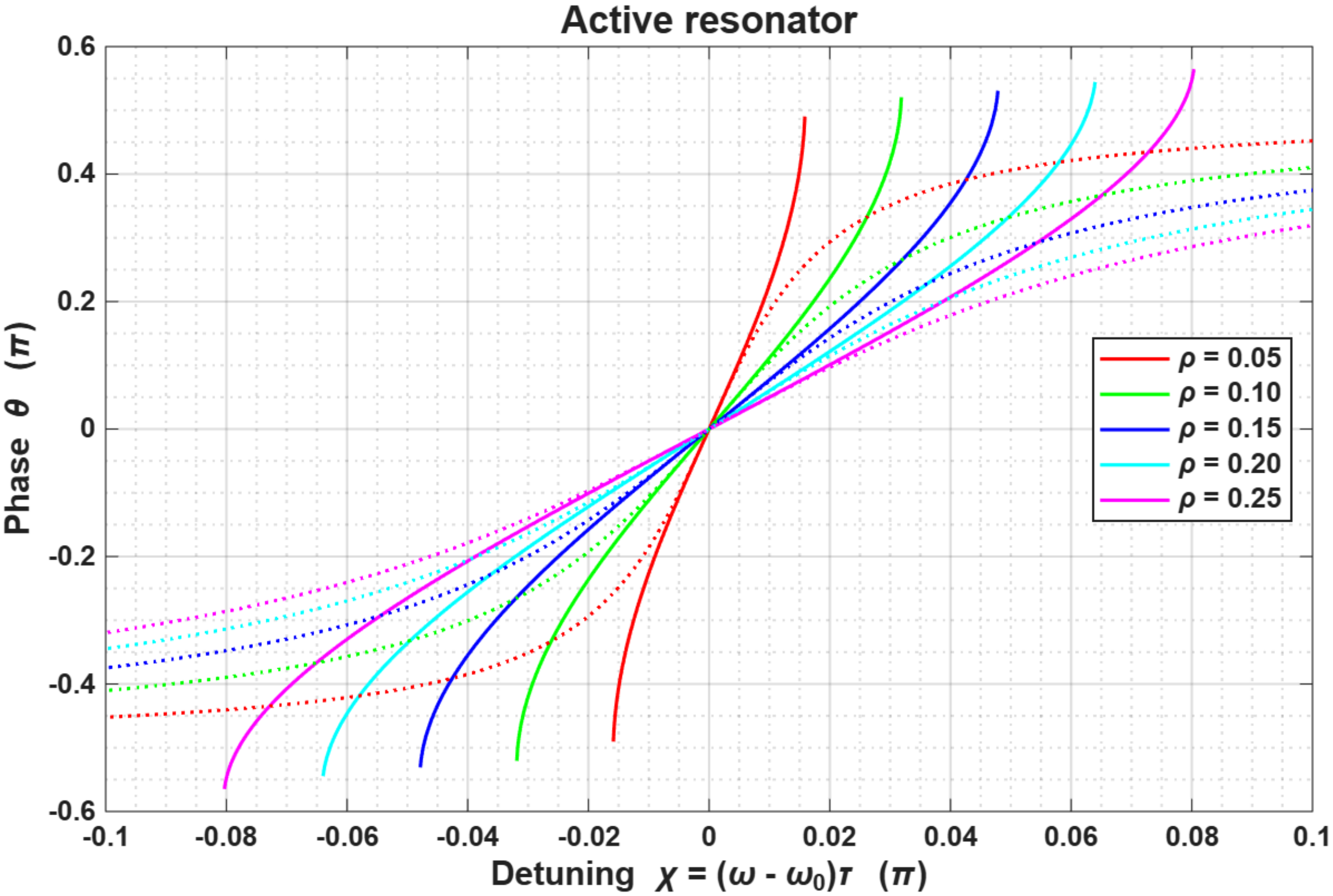

*Figure 5. Phase responses of an active resonator (solid) and a passive resonator having the same on-resonance phase slope (dotted), for several injection ratios $\rho$. The active-resonator curves are restricted to stable equilibria. Phase is expressed in units of $\pi$, and detuning $\chi = (\omega - \omega_0)\tau$ in units of $\pi$.*

Equilibria exist over the detuning interval:

$$\chi \in [-\sin^{-1}(\rho), \sin^{-1}(\rho)] \quad 0 < \rho < 1$$

*Equation 24*

whose endpoints are the locking boundaries. Over this interval, $|\sin \chi| \leq \rho$ , so the principal arcsine branch in Equation 23 gives:

$$\vartheta \in [-\pi/2 - \sin^{-1}(\rho), \pi/2 + \sin^{-1}(\rho)]$$

*Equation 25*

coinciding with the stable equilibrium branch derived in Appendix A.2. The inverse response $\psi^{-1}(\chi; \rho)$ is therefore continuous and bijective between the locking and stable-phase intervals, with marginal stability at their endpoints.

Differentiating Equation 23 gives the active-resonator group delay:

$$\tau_g = \frac{d\vartheta}{d\omega} = \tau \left[ 1 + \frac{\cos(\chi)}{\sqrt{\rho^2 - \sin^2(\chi)}} \right]$$

*Equation 26*

At resonance, $\tau_g(0) = \tau(1 + \rho)/\rho = \tau/\eta$; $\tau_g$ diverges as $|\chi| \to \sin^{-1}\rho$.

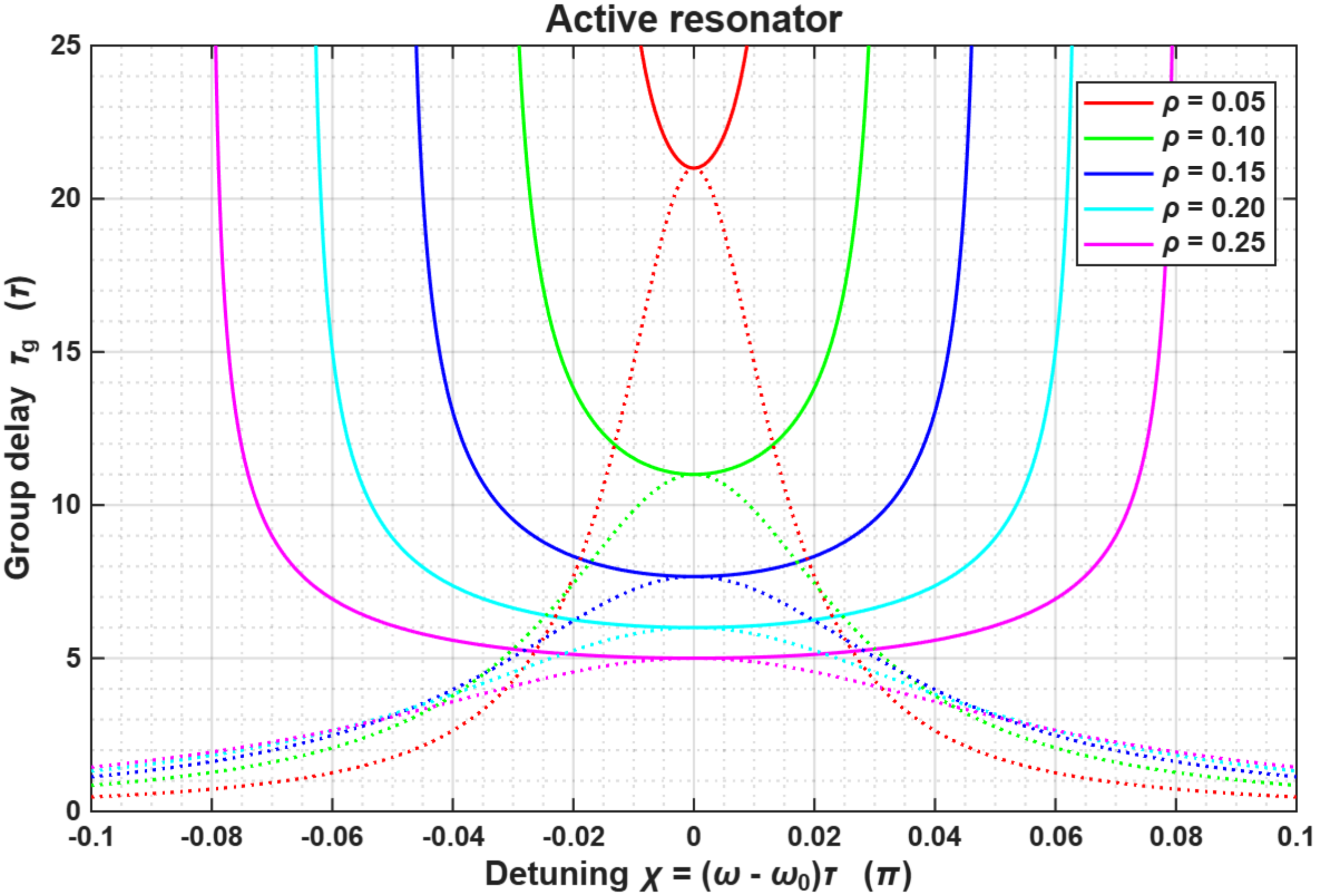

*Figure 6. Group-delay responses of an active resonator (solid) and a passive resonator having the same on-resonance group delay (dotted). Group delay $\tau_g$ is expressed in units of $\tau$, and detuning $\chi$ in units of $\pi$.*

Near a natural frequency, the steep active-resonator phase response provides strong frequency selectivity within an outer oscillator satisfying the Barkhausen condition. Its group-delay response nevertheless differs qualitatively from that of a passive resonator having the same on-resonance slope: the passive response is Lorentzian and maximal at resonance, whereas the active response is U-shaped, minimal at resonance and divergent at the locking boundaries, as Figure 5 and Figure 6 show. The injection-locking phase convention used here is opposite to the conventional transmission-phase convention, for which positive group delay corresponds to negative phase slope; Figure 6 accounts for this sign difference.

## 4.3. Dual-delay single-oscillator architecture

As shown in Figure 4, either delay-path of the $\mathcal{O}_{1,2}$ oscillator may be treated as the injection-locked active resonator, with the other providing delayed feedback around the outer ring.

The effective injection ratios of the complementary partitions satisfy $\rho_1\rho_2 = 1$. Except for the symmetric case $\rho_1 = \rho_2 = 1$, one is therefore below unity and the other above it. Choosing the partition with $0 < \rho_j < 1$ permits direct use of the injection-locking relations of Section 4.2; the complementary partition is physically equivalent but requires the inverse phase relation to be reformulated for $\rho_j > 1$.

For the partition of Figure 4(a), with $0 < \rho_2 \leq 1$, the outer-ring Barkhausen condition is:

$$\chi_1 + \chi_2 + \sin^{-1}(\sin(\chi_2)/\rho_2) = 0 \bmod 2\pi$$

*Equation 27*

subject to $|\chi_2| \leq \sin^{-1}\rho_2$. For the complementary partition of Figure 4(b), with $0 < \rho_1 \leq 1$, it is:

$$\chi_2 + \chi_1 + \sin^{-1}(\sin(\chi_1)/\rho_1) = 0 \bmod 2\pi$$

*Equation 28*

subject to $|\chi_1| \leq \sin^{-1}(\rho_1)$.

Equal weighting gives the symmetric limiting case $\rho = 1$. Although this lies at the boundary of the adopted formulation, the resulting two-tap transversal filter has exact spectral zeros and provides the architecture’s strongest possible sidemode discrimination.

Experimental dual-loop OEOs commonly use strongly disparate delays. For example, reference [11] employs approximately $5\text{ km }(\tau_1 \sim 25\ \mu\text{s})$and $100\text{ m }(\tau_2 \sim 0.5\ \mu\text{s})$of fibre. The convenient partition assigns the short-delay path to the active resonator and the long-delay path to the weaker delayed injection, giving $\rho < 1$. Candidate oscillation frequencies are then localised about the long-delay resonances but must lie within a locking interval centred on a short-delay resonance. Because the latter have a much larger FSR, each locking interval contains only a few long-delay resonances.

Strongly disparate delays and weak injection can therefore provide substantial mode selectivity but introduce a phase-noise trade-off. Reducing the long-delay-path weight narrows the active-resonator locking interval and improves mode discrimination, while reducing the effective delay governing near-carrier phase noise; in the limiting case, the system approaches the noisier short-delay oscillator. Conversely, two similar long delays preserve a large effective delay but provide weak transversal-filter discrimination, reducing to $\mathcal{O}_{1,1}$ when the delays are equal. The $\mathcal{O}_{2,2}$ architecture avoids this particular trade-off by retaining two long-delay oscillator states whose distinct active-resonator combs provide Vernier localisation. This advantage requires sufficiently close coincidence of a narrow-resonance pair to maintain mutual locking, leading to the implementation challenges considered in Section 6.

## 4.4. Ring of two active resonators

The distinguishing feature of $\mathcal{O}_{2,2}$ is the presence of two active resonators in the outer ring, rather than the single active resonator of $\mathcal{O}_{1,2}$. In practice, cross-injection path-length differences introduce phase biases into the outer-ring Barkhausen condition of Equation 22.

For unequal component delays, the active resonators have different FSRs and generate offset combs of narrow resonances. A locked equilibrium exists only where a resonance pair approaches sufficiently closely for the two locking intervals to overlap. The component resonators thereby restrict oscillation to their respective natural-frequency neighbourhoods, while outer-ring phase closure selects the pairs capable of supporting a common locked frequency. This is the active-resonator interpretation of the Vernier localisation and common-phase-bias dependence derived in Section 3.

# 5. Phase noise, sidemode suppression & mode-selection

## 5.1. Linearized phase-noise model

To expose the principal phase-noise behaviour, matched bandpass filters, $\tau_{R1} = \tau_{R2} = \tau_R$, negligible cross-injection phase bias, $\xi_1 = \xi_2 = 0$, and symmetric injection, $\rho_1 = \rho_2 = \rho$, are assumed for simplicity of exposition. Linearization of the coupled evolution equations about a locked equilibrium, followed by Fourier transformation, gives the linear relation derived in Appendix C:

$$\delta\boldsymbol{\theta} = \boldsymbol{L}\,\delta\boldsymbol{\phi} \quad ; \quad \boldsymbol{L} = \frac{1}{1-\eta^2\mathcal{H}_1\mathcal{H}_2}\begin{bmatrix} \mathcal{H}_1 & \eta\mathcal{H}_1\mathcal{H}_2 \\ \eta\mathcal{H}_2\mathcal{H}_1 & \mathcal{H}_2 \end{bmatrix}$$

$$\delta\boldsymbol{\theta} = [\widehat{\delta\theta}_1 \quad \widehat{\delta\theta}_2]^{\boldsymbol{T}} \quad ; \quad \delta\boldsymbol{\phi} = [\widehat{\delta\phi}_1 \quad \widehat{\delta\phi}_2]^{\boldsymbol{T}}$$

*Equation 29*

where the accent denotes the Fourier transform and $\delta\theta_1$ and $\delta\theta_2$ are the output phase noise generated by the internal phase fluctuations $\delta\phi_1$ and $\delta\phi_2$, respectively. The functions $\mathcal{H}_1$ and $\mathcal{H}_2$ are the corresponding internal-fluctuation-to-output phase transfer functions of the individual component oscillators:

$$\mathcal{H}_1(\omega) = \frac{H(\omega)\exp\left(-i\omega\tau_{D_1}\right)}{1-(1-\eta)H(\omega)\exp\left(-i\omega\tau_{D_1}\right)}$$

*Equation 30*

$$\mathcal{H}_2(\omega) = \frac{H(\omega)\exp\left(-i\omega\tau_{D_2}\right)}{1-(1-\eta)H(\omega)\exp\left(-i\omega\tau_{D_2}\right)}$$

*Equation 31*

The common baseband-equivalent transfer function of the matched bandpass filters is:

$$H(\omega) = 1/(1+i\omega\tau_R)$$

*Equation 32*

The parameter $\eta$ is the local slope of the injection-induced phase shift with respect to the relative phase $\theta$, evaluated at the equilibrium operating point $\vartheta$:

$$\eta = \left.\frac{d\psi}{d\theta}\right|_{\vartheta} = \frac{\rho\cos(\vartheta)+\rho^2}{1+2\rho\cos(\vartheta)+\rho^2}$$

*Equation 33*

At zero-detuning equilibrium, $\vartheta = 0$, Equation 33 gives exactly $\eta = \rho/(1+\rho)$; this expression remains a useful approximation over a substantial neighbourhood of the operating point.

The stochastic internal phase fluctuations are characterised by their spectral-density matrix. The corresponding output phase-noise spectral-density matrix is:

$$\boldsymbol{S_\theta} = \boldsymbol{L}\boldsymbol{S_\phi}\boldsymbol{L}^\dagger \quad ; \quad \boldsymbol{S_\theta} = \begin{bmatrix} S_{\delta\theta_1\delta\theta_1} & S_{\delta\theta_1\delta\theta_2} \\ S_{\delta\theta_2\delta\theta_1} & S_{\delta\theta_2\delta\theta_2} \end{bmatrix} \quad ; \quad \boldsymbol{S_\phi} = \begin{bmatrix} S_{\delta\phi_1\delta\phi_1} & S_{\delta\phi_1\delta\phi_2} \\ S_{\delta\phi_2\delta\phi_1} & S_{\delta\phi_2\delta\phi_2} \end{bmatrix}$$

*Equation 34*

where the diagonal components of $\boldsymbol{S_\theta}$, $\boldsymbol{S_\phi}$ are the individual phase-noise and phase fluctuation power-spectral densities, and the off-diagonal components are their cross-spectral densities.

Assuming that the internal phase fluctuations of the two component oscillators are statistically independent, the input cross-spectral densities vanish, and Equation 34 reduces to:

$$\begin{bmatrix} S_{\delta\theta_1\delta\theta_1} \\ S_{\delta\theta_2\delta\theta_2} \end{bmatrix} = \frac{1}{|1-\eta^2\mathcal{H}_1\mathcal{H}_2|^2}\begin{bmatrix} |\mathcal{H}_1|^2 & 0 \\ 0 & |\mathcal{H}_2|^2 \end{bmatrix}\begin{bmatrix} 1 & |\eta\mathcal{H}_2|^2 \\ |\eta\mathcal{H}_1|^2 & 1 \end{bmatrix}\begin{bmatrix} S_{\delta\phi_1\delta\phi_1} \\ S_{\delta\phi_2\delta\phi_2} \end{bmatrix}$$

*Equation 35*

Equation 35 is particularly convenient for interpretation in terms of the active-resonator ring. However, when the measured output is a linear combination of the two oscillator signals, the full spectral-density matrix of Equation 34 must be retained: mutual coupling generally correlates the output phase fluctuations even when their internal sources are uncorrelated.

## 5.2. Spectral interpretation

Unless otherwise specified, $\omega$ denotes angular-frequency offset from the carrier in the phase-noise analysis, whereas $f = \omega/(2\pi)$ denotes the corresponding offset frequency in Hertz.

Figure 7 illustrates the phase-noise spectrum predicted by Equation 35. The component oscillators have identical, uncorrelated internal phase fluctuations represented by the power-law spectral density:

$$S_{\phi\phi}(f) = c_{-2}f^{-2} + c_{-1}f^{-1} + c_0 \;\; \mathrm{rad}^2/\mathrm{Hz}$$

$$c_{-2} = 1 \times 10^{-8}\ \mathrm{rad}^2\mathrm{Hz} \quad c_{-1} = 1.5 \times 10^{-10}\ \mathrm{rad}^2 \quad c_0 = 1 \times 10^{-15}\ \mathrm{rad}^2/\mathrm{Hz}$$

*Equation 36*

The coefficients are representative of experimentally observed oscillator phase fluctuations and are also used for the stochastic sources in the nonlinear simulations. Figure 7(a) shows the resulting intrinsic spectrum.

Injection locking quenches the independent free oscillations of the component oscillators, but the mutually locked pair remains autonomous through its outer ring. At equilibrium, the outer-ring loop gain $\eta^2 H_1 H_2$ is unity[1]. The scalar factor preceding the matrix in Equation 35 therefore contains the zero-offset pole characteristic of a free-running oscillator. Thus, mutual locking does not eliminate the autonomous character of the composite oscillator.

The rightmost matrix in Equation 35 transforms the intrinsic phase-noise densities into the effective fluctuations incident on the two active resonators. For ring 1, these comprise its intrinsic fluctuations together with those injected from ring 2, $|\eta H_2|^2 S_{\delta\phi_2\delta\phi_2}$; the corresponding expression for ring 2 follows by interchanging the indices. Figure *7*(b) illustrates the effective spectrum for ring 1.

The injection-transfer functions $\eta H_1$ and $\eta H_2$ exhibit resonances of unit magnitude and anti-resonances of magnitude approximately $\eta$. Their resonance bandwidths scale with the injection parameter $\eta$. Consequently, under weak injection, the intrinsic phase fluctuations dominate the effective phase-fluctuation spectrum, while fluctuations injected from the other ring produce narrow spectral enhancements of at most 3 dB when the intrinsic fluctuations are uncorrelated. Owing to the difference between the two delay times, these enhancements are detuned from almost all resonances of the receiving ring.

The central diagonal matrix in Equation 35 describes filtering by the two injection-locked active resonators. For ring 1, it transforms the effective fluctuations of Figure 7(b) into the filtered spectrum of Figure 7(c). The scalar outer-ring factor then accounts for the collective resonance, including the zero-offset free-oscillator pole, producing the output spectrum of Figure 7(d).

The slightly different FSRs of the component oscillators cause their resonance combs to detune progressively and realign at the Vernier revival frequency. Although this detuning is not resolved in the individual-ring spectra of Figure 7, it determines the global sidemode structure. Revivals sufficiently far from the carrier are attenuated by the RF bandpass filters; for the parameters of Figure 7, the nominal revival near $1\ \mathrm{MHz}$ is strongly suppressed.

[1] This is ensured by the gain saturation mechanism. For simplicity in the phase noise analysis, it is assumed that the passband centre frequency of the bandpass filter coincides with the targeted common resonance.

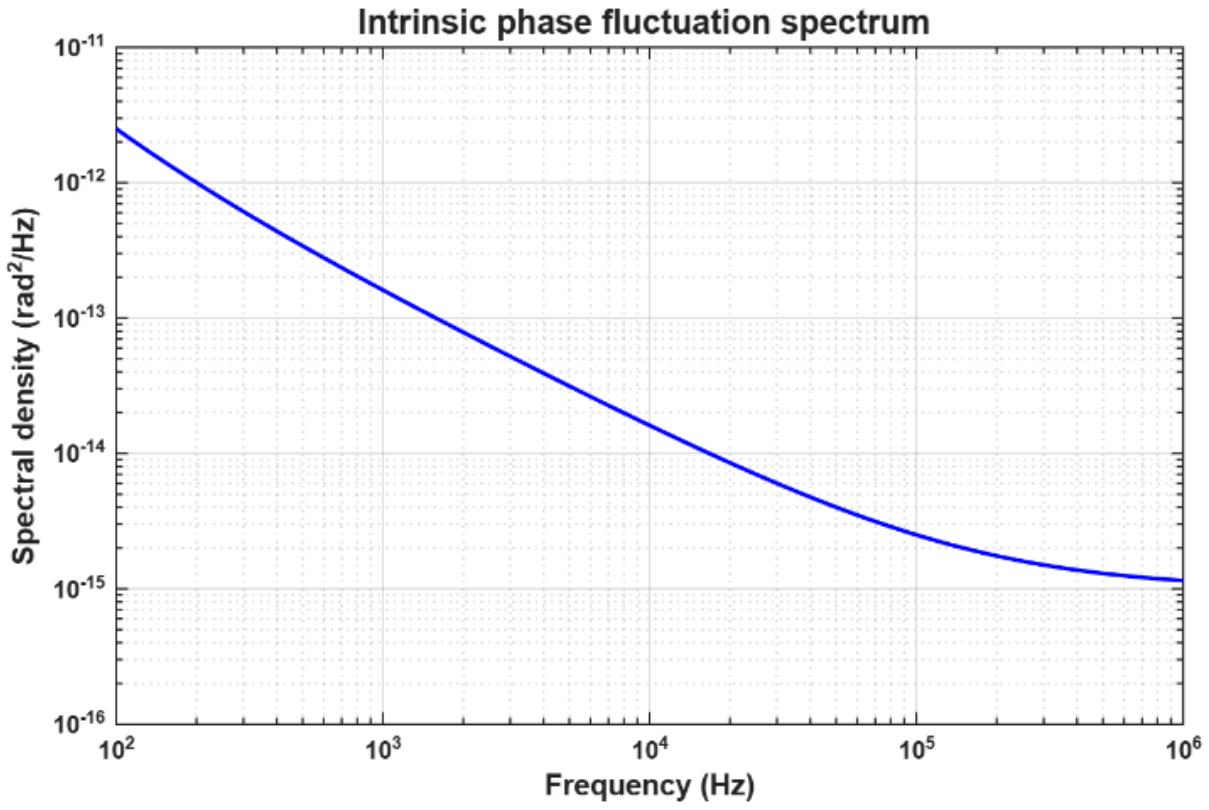

(a) Power law intrinsic phase fluctuation spectrum Equation 36.

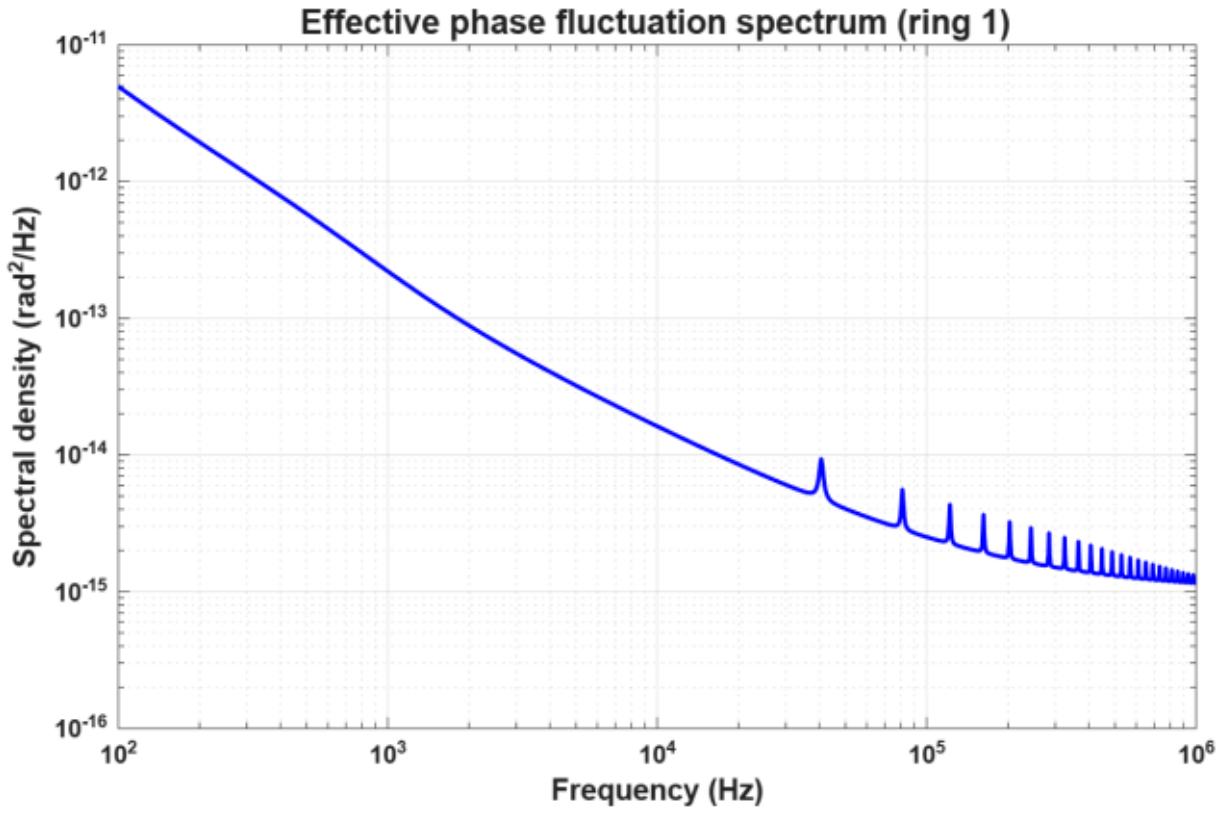

(b) Correction of (a) for noise injected by ring 2 into ring 1.

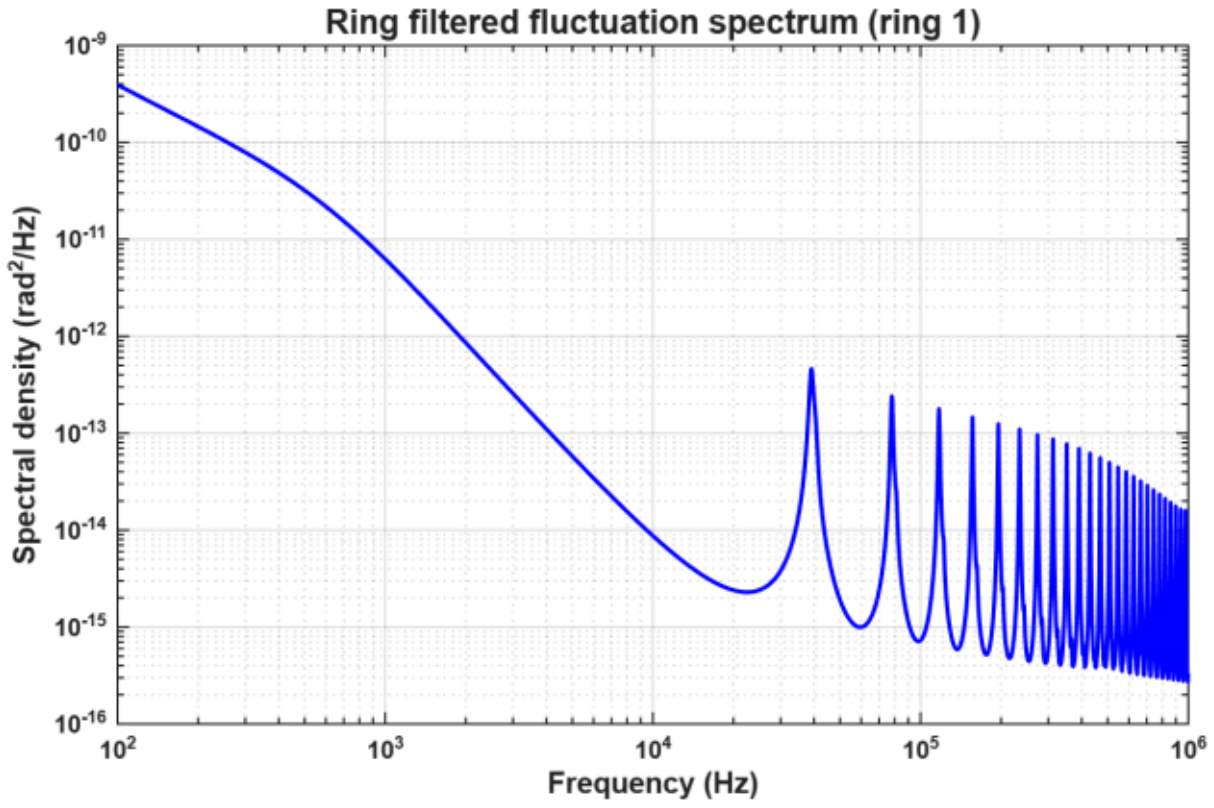

(c) Filtering of (b) by the injection locked ring 1 oscillator

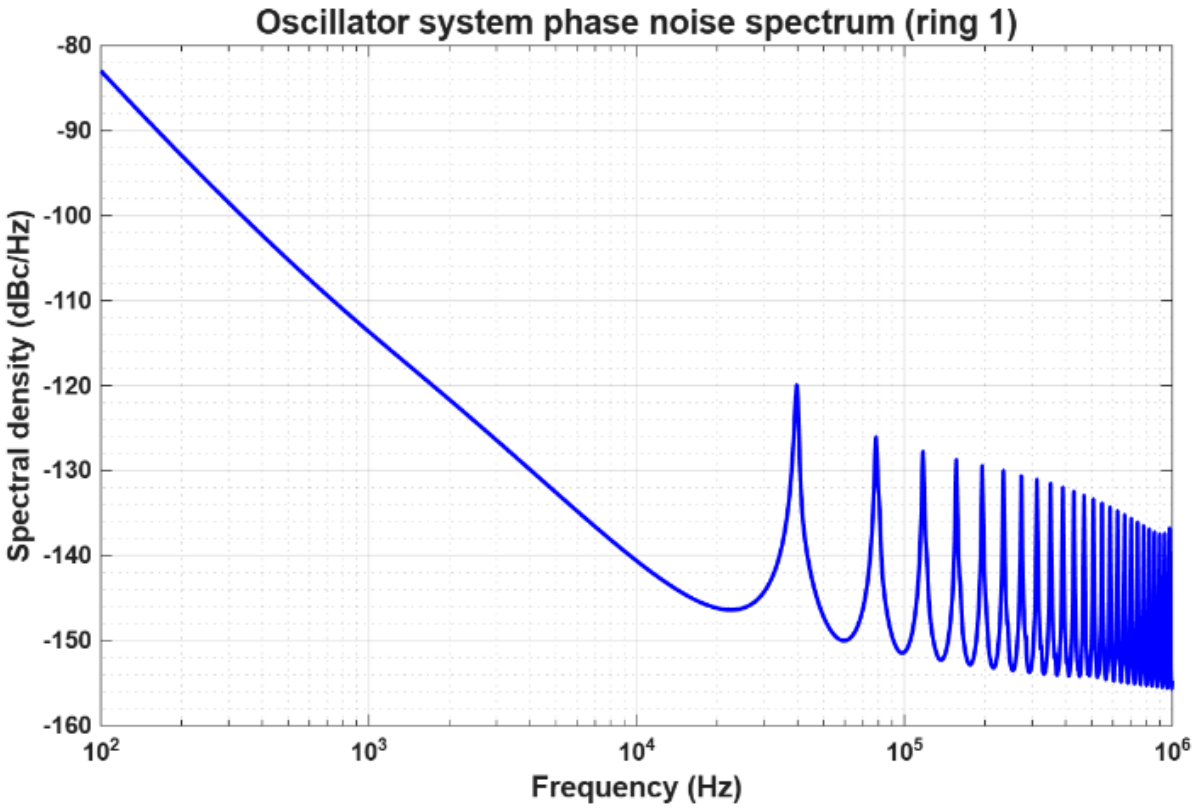

(d) Outer ring correction of (c)

*Figure 7. Construction of the phase-noise spectrum of component oscillator 1 of the $O_{2,2}$ cross-injection dual oscillator predicted by Equation 35 using the intrinsic phase-fluctuation spectrum of Equation 36 and the parameter values of Table 4: (a) intrinsic phase-fluctuation spectrum; (b) effective phase-fluctuation spectrum including noise injected from oscillator 2; (c) spectrum following filtering by oscillator 1 acting as an active resonator; and (d) resulting oscillator phase-noise spectrum following the outer-ring correction. The corresponding spectra for component oscillator 2 are similar, with the roles of the two oscillators interchanged.*

## 5.3. Near carrier phase noise

In the near-carrier limit, $\omega(\tau_1 + \tau_2) \ll 1$, Equation 29 reduces to:

$$\begin{bmatrix} \widehat{\delta\theta_1} \\ \widehat{\delta\theta_2} \end{bmatrix} \longrightarrow \frac{1}{i\omega(\tau_1 + \tau_2)} \begin{bmatrix} 1 & 1 \\ 1 & 1 \end{bmatrix} \begin{bmatrix} \widehat{\delta\phi_1} \\ \widehat{\delta\phi_2} \end{bmatrix} \quad ; \quad |\omega(\tau_1 + \tau_2)| \ll 1$$

*Equation 37*

The two output phase fluctuations are consequently identical to first order and are driven by the same sum $\delta\phi_1 + \delta\phi_2$ of internal fluctuations. Near the carrier, the mutually locked pair therefore behaves as a single oscillator with effective delay $\tau_1 + \tau_2$.

Assuming uncorrelated internal phase fluctuations, the corresponding near-carrier phase-noise spectral densities are:

$$S_{\delta\theta_1}(\omega) = S_{\delta\theta_2}(\omega) \cong \left(S_{\delta\phi_1}(\omega) + S_{\delta\phi_2}(\omega)\right) / \left(\omega(\tau_1 + \tau_2)\right)^2$$

*Equation 38*

For $\tau_1 \simeq \tau_2$ and $S_{\delta\phi_1} \simeq S_{\delta\phi_2}$, each component output therefore exhibits a $3\ \mathrm{dB}$ reduction in near-carrier phase noise relative to a single-delay oscillator $\mathcal{O}_{1,1}$ having a comparable delay and intrinsic phase-fluctuation density.

## 5.4. Sidemode suppression

Mutual injection substantially suppresses the sidemode resonances of the component oscillators. Within the passband of the RF bandpass filter, the active-resonator response limits the resonance enhancement to approximately $1/\eta$ in amplitude, whereas in the free-oscillator limit, $\eta \to 0$, the sidemode resonances are constrained primarily by the RF bandpass filter. The residual comb of active-resonator resonances nevertheless remains the principal source of the sidemode structure in the phase-noise spectrum of Figure 7(d).

The different FSRs of the two active resonators prevent most residual sidemodes from being simultaneously reinforced in both component oscillators. This provides the basis for the Vernier sidemode suppression examined numerically in Section 7.

# 6. Practical RF-Photonic Implementation

## 6.1. Implementation requirements

The active-resonator perspective exposes two principal challenges to practical implementation: maintaining near coincidence of the narrow resonances of the two component oscillators in the presence of environmental perturbations and minimising the cross-path phase bias that detunes the outer-ring phase condition. A third potential impairment, misalignment of the centre frequencies of the two RF bandpass filters, is shown to be less restrictive.

## 6.2. Resonance coincidence drift

The preferred operating point is near the centre of the active-resonator locking range, where detuning from the natural frequency vanishes. Although the active-resonator group delay is minimal at this point and diverges at the locking boundaries, the divergent phase slope near those boundaries converts small detuning fluctuations into large phase fluctuations. Minimum phase noise is therefore expected near zero detuning, increasing towards the locking boundaries and ultimately giving way to loss of lock.

For zero cross-path phase bias, $\rho = 0.125$ and $\tau_G = 25\ \mu\mathrm{s}$, Equation 18 gives a maximum natural-frequency detuning of approximately $1.6\ \mathrm{kHz}$. By comparison, an experimental OEO employing $5\ \mathrm{km}$ of fibre exhibited a frequency drift of $160\ \mathrm{kHz}$ over $10$–$85^\circ\mathrm{C}$ [12]. Maintaining resonance coincidence against environmental perturbations is therefore a significant implementation challenge.

From Equation 26, the on-resonance group delay is $\tau_g(0) = \tau/\eta$. A passive resonator having the same group delay would have bandwidth $\Delta\omega = 2\eta/\tau$ and quality factor $Q = \omega_0\tau/(2\eta)$, corresponding to $\Delta f \approx 1.4\ \mathrm{kHz}$ and $Q \approx 7 \times 10^6$ for the representative parameters. The resonance-stability requirement is therefore characteristic of very high effective resonator $Q$, rather than peculiar to active resonators.

## 6.3. Cross-path phase bias

The steep phase responses of the two active resonators make the outer-ring equilibrium sensitive to changes in natural frequency, delay and cross-path phase bias. Although gain saturation regulates the loop-gain magnitudes, the existence of a locked equilibrium remains constrained by phase closure.

The common cross-path phase bias $2\xi = \xi_1 + \xi_2$ determines the available weak-injection locking range through Equation 16 and Equation 17. Its maximum occurs for $\xi = 0 \ (\mathrm{mod}\ \pi)$, and its minimum for $\xi = \pi/2 \ (\mathrm{mod}\ \pi)$:

$$R_{min} = \left| \sqrt{(\tau_2/\tau_1)}\rho_1 - \sqrt{(\tau_1/\tau_2)}\rho_2 \right| \quad ; \quad R_{max} = \sqrt{(\tau_2/\tau_1)}\rho_1 + \sqrt{(\tau_1/\tau_2)}\rho_2$$

*Equation 39*

Cross-path phase bias also pulls the locked frequency away from zero detuning. For identical component oscillators, Equation 22 reduces to:

$$\xi_1 + \xi_2 - 2\psi^{-1}(\chi(\omega); \rho\,) = 0 \quad \mathrm{mod}\ 2\pi$$

*Equation 40*

For $\xi = 0$, the locked frequency coincides with the common natural frequency $\omega_0$. Non-zero common phase bias requires a compensating active-resonator phase shift, producing frequency pulling and, for sufficiently large bias, loss of the locked equilibrium. Operation with $|\xi| \ll 1$ is therefore desirable both to maximise the locking range and to maintain low phase noise.

At $10\ \mathrm{GHz}$, millimetre-scale differential electrical path lengths can produce appreciable cross-path phase bias. The cross-injection coupler must therefore provide closely matched modulation-transfer delays in its through and cross paths.

## 6.4. RF filter alignment

The difference between the two component-oscillator delays produces Vernier revivals when $\omega\tau_d = 0 \ (\mathrm{mod} 2\pi)$, corresponding to a revival spacing $1/\tau_d$ in frequency. For $\tau_d \sim 1\ \mu\mathrm{s}$, the first revival therefore occurs at an offset of approximately $1\ \mathrm{MHz}$. The RF bandpass filters should provide sufficient attenuation of these distant revivals while maintaining substantial overlap of their passbands about the intended oscillation frequency. Consequently, the required filter alignment is governed primarily by their bandwidth relative to their centre-frequency mismatch, rather than by their absolute centre-frequency accuracy.

Measurements of two nominally identical $10\ \mathrm{GHz}$ dielectric resonators (Figure 8) show a centre-frequency separation of approximately $340\ \mathrm{kHz}$, compared with a measured $-3\ \mathrm{dB}$ bandwidth of $3.4\ \mathrm{MHz}$. The mismatch is therefore only about $10\%$ of the filter bandwidth, leaving substantial passband overlap. RF-filter alignment is consequently much less restrictive than resonance coincidence or cross-path phase-bias control.

The nonlinear simulations of Section 7 further show that adequate suppression of Vernier revivals can be maintained with an RF bandpass filter in only one component oscillator. Exact filter matching is therefore unnecessary, although matched filtering remains preferable for symmetric operation.

## 6.5. Shared-fibre delay architecture

The resonance-coincidence and phase-bias requirements motivate the RF-photonic architecture of Figure 9. Wavelength-division multiplexing allows the two oscillators to share a long-fibre delay, while a short additional fibre section establishes the differential delay required for Vernier selection.

Optical cross-injection following wavelength demultiplexing permits the dominant delay to be shared without merging the two oscillator states.

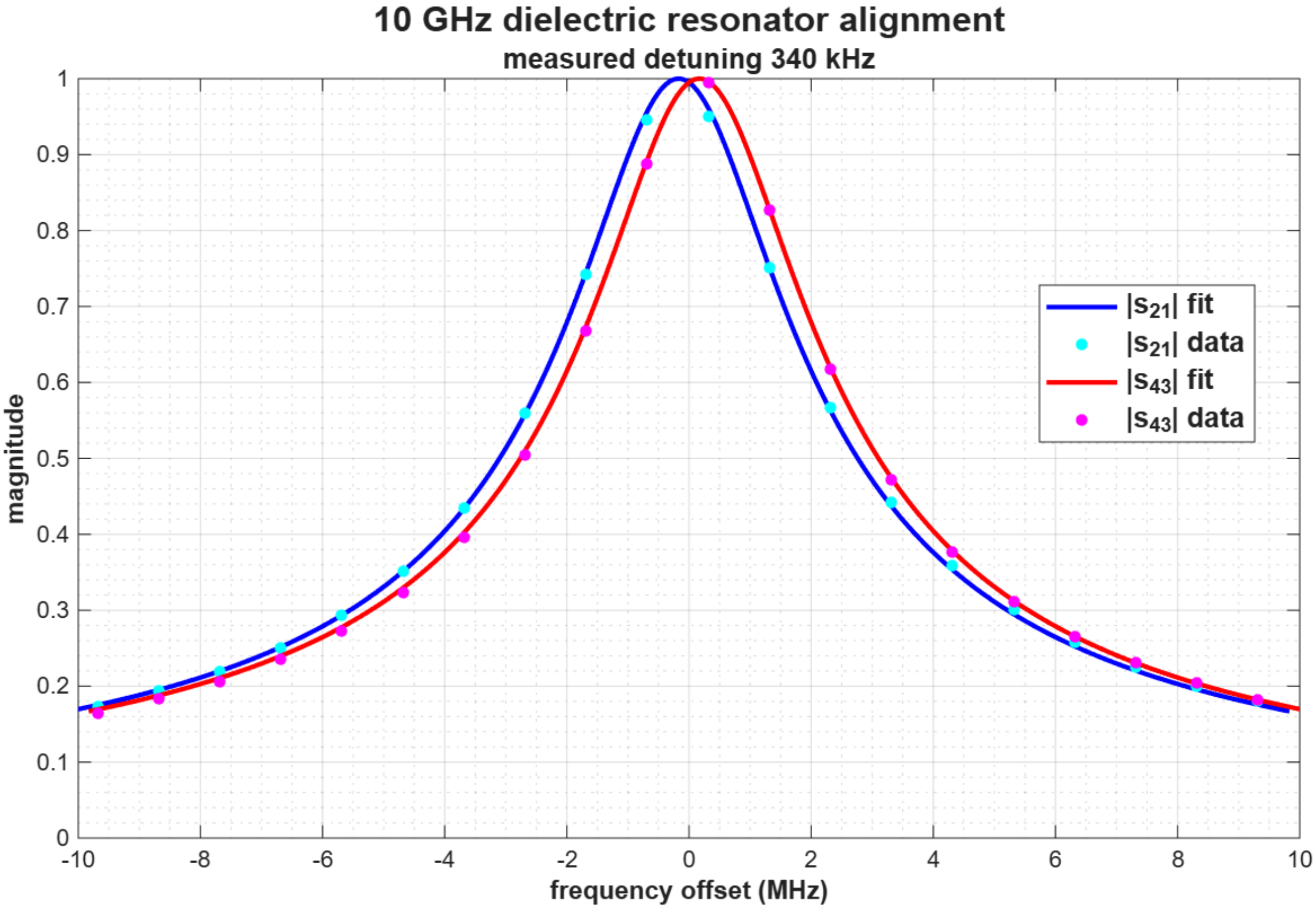

*Figure 8. Measured transmission magnitudes of two nominally identical* $10\text{ GHz}$ dielectric *resonators. The linear magnitude scale emphasises differences between their passbands. The measured centre-frequency separation is approximately* $340\text{ kHz}$*, compared with a* $-3\text{dB}$ *bandwidth of approximately* $3.4\text{ MHz}$*.*

A related shared-fibre geometry has been demonstrated experimentally in a high-performance dual-loop OEO. Wang and Yao [13] employed $4.5\text{ km}$ of common fibre and an additional $180\text{ m}$ section in one path, giving loop lengths of $4.5$ and $4.68\text{ km}$. The similar-delay configuration provided lower phase noise, while the Vernier effect increased the effective mode spacing to $1.14\text{ MHz}$.

The proposed implementation retains this common/differential fibre geometry but differs fundamentally in oscillator topology. Separate modulation before wavelength multiplexing and separate detection after demultiplexing preserve two independent oscillator states, coupled through the photonic cross-injection coupler. The demonstrated shared-fibre approach is thereby extended from $\mathcal{O}_{1,2}$ to $\mathcal{O}_{2,2}$.

With separate $5.0$ and $5.2\text{ km}$ fibre spools, environmental perturbations act independently on almost the entire delay of each oscillator. Sharing approximately $5\text{ km}$ of fibre instead converts most delay drift into common-mode drift, leaving the additional $200\text{ m}$ section as the principal source of differential resonance displacement. For an unconstrained $200\text{ m}$ differential section having a representative coefficient of $40\text{ ps km}^{-1}\text{K}^{-1}$, a $1\text{ K}$ temperature change would produce approximately $8\text{ ps}$ of differential-delay change, corresponding to a resonance displacement of approximately $3.2\text{ kHz}$ at $10\text{ GHz}$ for a $25\ \mu s$ round-trip delay. This exceeds the representative $1.6\text{ kHz}$ mutual-locking range identified in Section 6.2. Thermal and mechanical stabilisation of the differential fibre spool is therefore required, although its small physical size makes substantially tighter environmental control practical than for separate kilometre-scale spools.

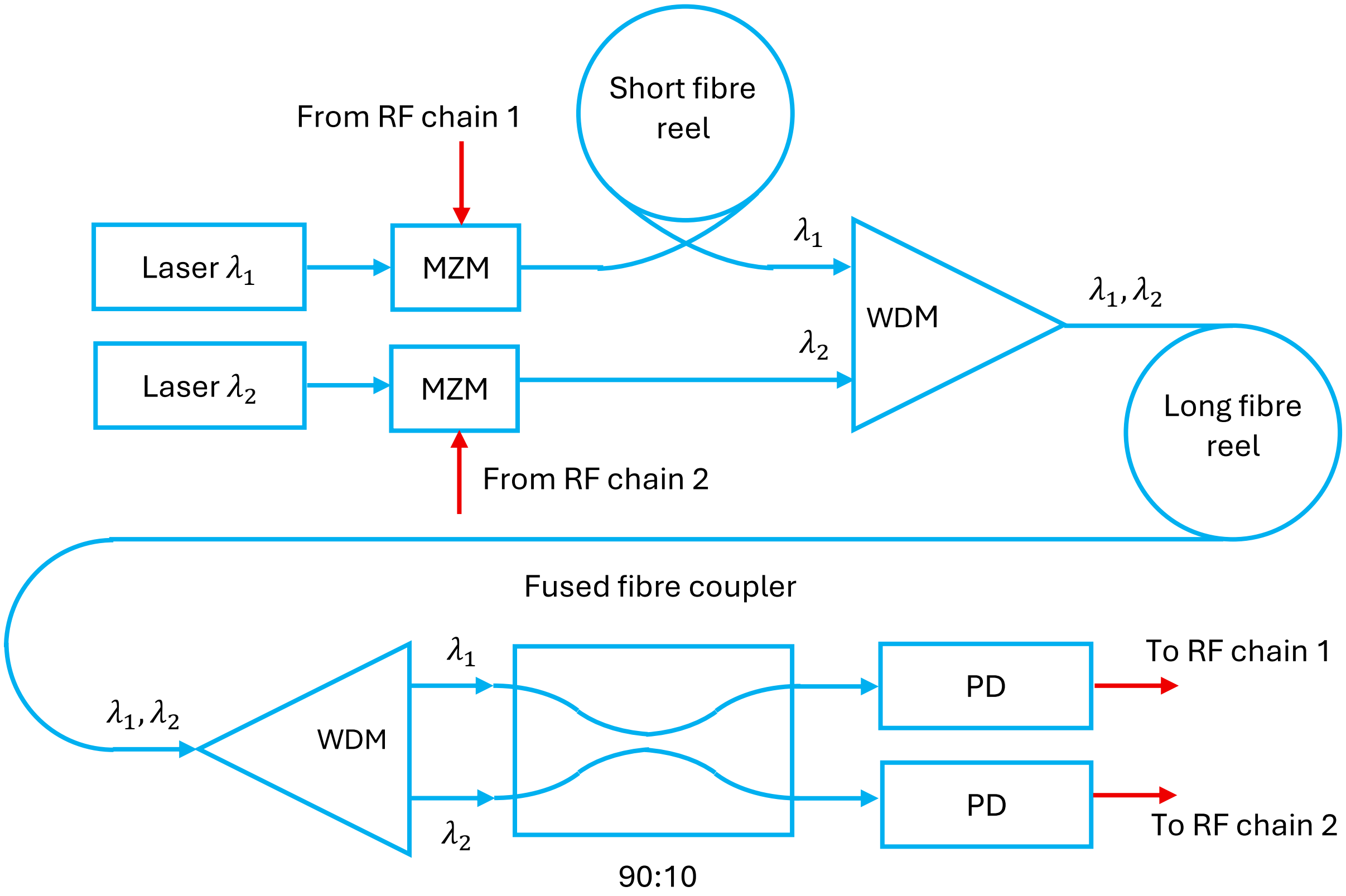

*Figure 9. RF-photonic delay and cross-injection subsystem. Wavelength-division multiplexing allows the two component oscillators to share the long-fibre spool that provides the dominant contribution to both delay times, while the short-fibre spool establishes their differential delay. Following wavelength demultiplexing, the fused-fibre coupler provides optical cross-injection before photodetection. The optical carriers are mutually incoherent, whereas their detected RF modulation components combine coherently in the electrical domain.*

Wavelength-division multiplexing introduces a fixed differential group delay through fibre chromatic dispersion. Taking $D \simeq 17\,\mathrm{ps/(nm\,km)}$ and a wavelength separation $\Delta\lambda = 20\,\mathrm{nm}$ gives approximately $340\,\mathrm{ps/km}$, or $1.7\,\mathrm{ns}$ over the shared $5\,\mathrm{km}$ fibre. This is only about $0.17\%$ of the intended differential delay $\tau_d \simeq 1\,\mu\mathrm{s}$. Chromatic dispersion therefore introduces a small static contribution to the differential delay rather than a dominant impairment and may be absorbed into the effective value of $\tau_d$.

Active compensation of common-mode delay drift has experimental precedent. Reference [12] demonstrated phase locking of an OEO to a system reference over a $75\,\mathrm{K}$ temperature range without a temperature-stabilised fibre enclosure, using a phase-locked loop incorporating a Cartesian vector controller/modulator. In the proposed architecture, such compensation could address common-mode drift, while passive thermal and mechanical stabilisation would control the differential fibre section.

## 6.6. Photonic cross-injection coupler

Cross-injection couples the RF modulation states rather than the coherent optical carrier fields. The two oscillators may therefore employ distinct, mutually incoherent optical wavelengths. Following wavelength demultiplexing, a fused-fibre coupler distributes each modulated carrier between the two photodetectors, where the corresponding RF modulation components combine coherently in the electrical domain.

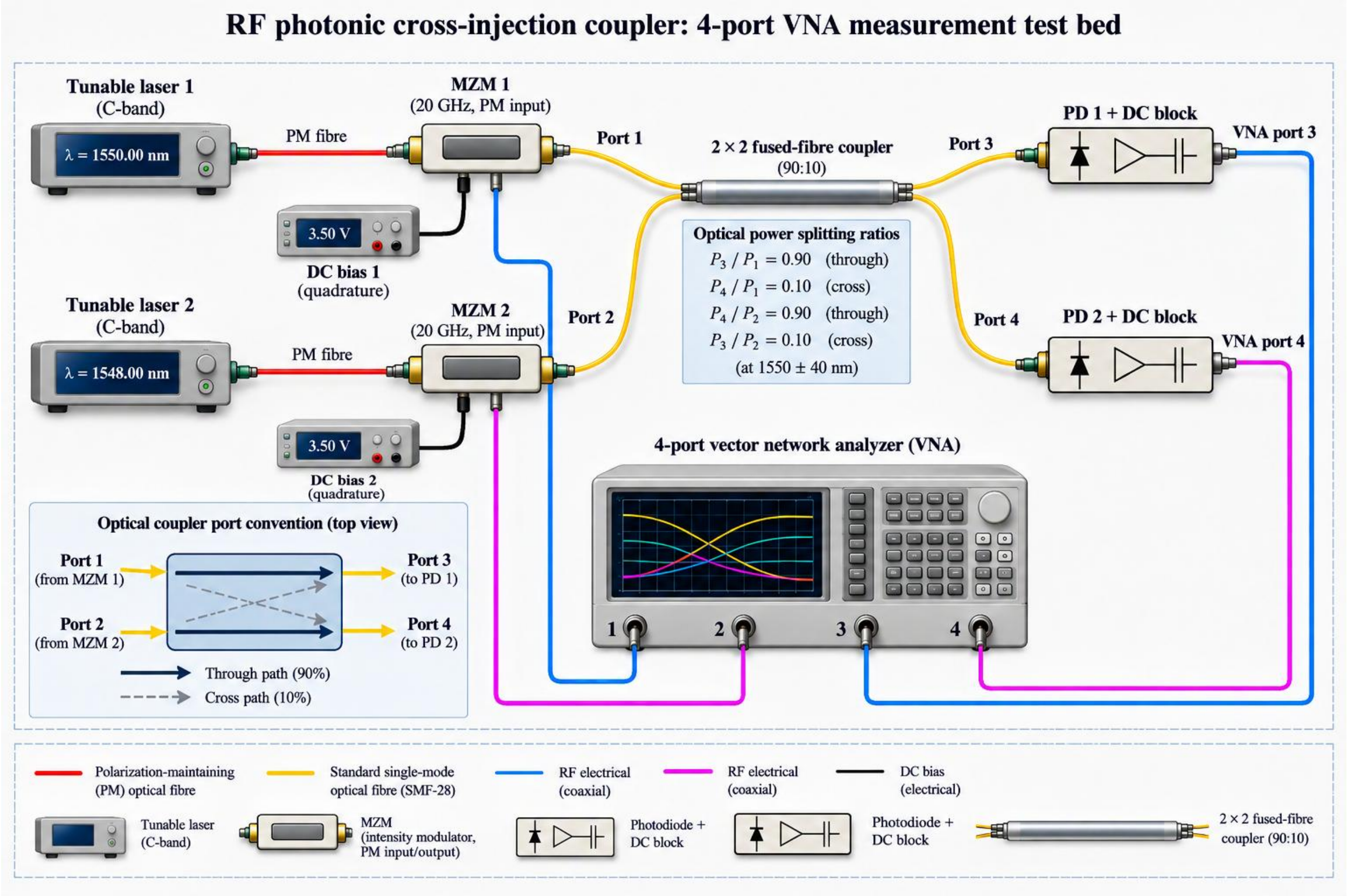

*Figure 10. 4-port VNA measurement test bed.*

| **Fused-fibre coupler measurements** | | | | | |
| --- | --- | --- | --- | --- | --- |
| $\lambda = 1550 \text{ nm}, T = 22°\text{C}$ | | | | | |
| | **Transmission** | | **Splitting** | **True loss** | **Excess loss** |
| **Ports** | **dB** | **%** | **%** | **dB** | **dB** |
| $1 \longrightarrow 3$ | 0.59 | 87.398 | 90.026 | 0.456 | 0.129 |
| $1 \longrightarrow 4$ | 10.14 | 9.683 | 9.974 | 10.011 | 0.129 |
| $2 \longrightarrow 3$ | 10.08 | 9.818 | 10.151 | 9.935 | 0.145 |
| $2 \longrightarrow 4$ | 0.61 | 86.896 | 89.849 | 0.465 | 0.145 |

*Table 2. Wideband fused-fibre coupler certified optical power measurements.*

A compact reciprocal fused-fibre coupler provides closely matched through-path and cross-path modulation-transfer delays. When their differential delay is sufficiently small, the RF transmission coefficients are approximately real and positive, giving negligible common cross-path phase bias. The coupler therefore directly addresses the requirement identified in Section 6.3.

## 6.7. Cross-injection coupler measurements

The RF-photonic coupler was characterised to determine its injection ratios and the coupling invariant defined in Appendix D. Certified optical-power measurements at $1550\ \mathrm{nm}$ establish the splitting ratios and excess losses (Table 2), from which the coupler parameters of Table 3 are calculated. The complete RF-photonic network was then measured using the four-port VNA arrangement of Figure 10. Two independently modulated optical carriers excite ports 1 and 2, and their detected RF signals form ports 3 and 4.

| **Fused fibre coupler injection ratio, splitting ratio, and invariant parameters** | |
| --- | --- |
| $\rho_1 = 9.818/87.398 = 0.1123$ | $\sigma_1 = 9.818/86.896 = 0.1130$ |
| $\rho_2 = 9.683/86.896 = 0.1114$ | $\sigma_2 = 9.683/87.398 = 0.1108$ |
| $\lvert\Pi\rvert = \sqrt{\rho_1\rho_2} = 0.1119$ | $\lvert\Pi\rvert = \sqrt{\sigma_1\sigma_2} = 0.1119$ |

*Table 3. Wideband fused-fibre coupler parameters derived from Table 2. The invariant is within 1% of the design target of* $|\Pi| = 1/9$*. The injection and splitting ratios are within 0.5% and 1% of the invariant respectively.*

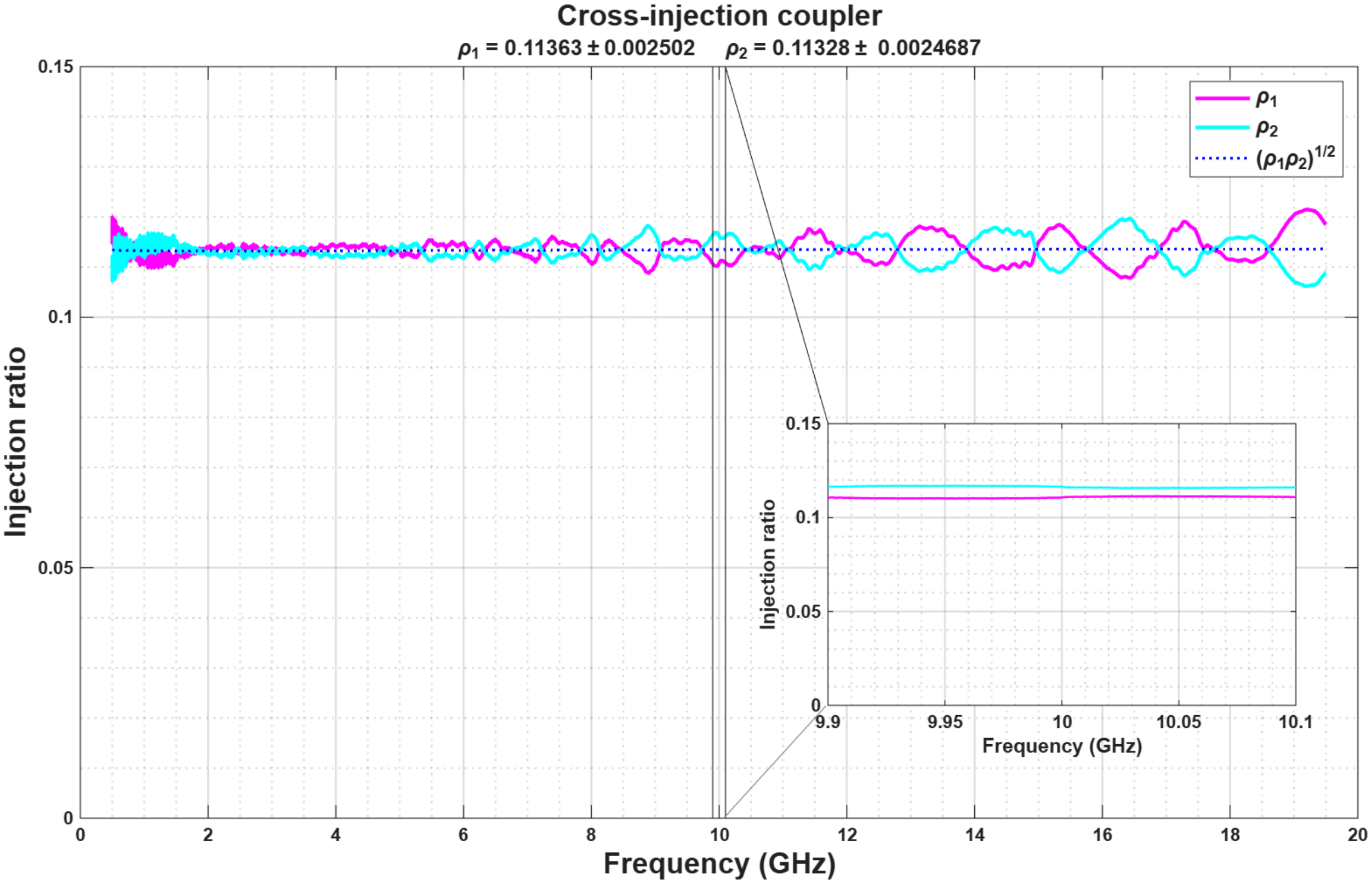

*Figure 11. Measured injection ratios* $\rho_1$ *and* $\rho_2$ *of the RF-photonic cross-injection coupler and their geometric mean* $\sqrt{\rho_1\rho_2} = |\Pi|$*. The inset expands the region around the intended* $10\ GHz$ *operating frequency. The individual injection ratios exhibit modest path-dependent variation, whereas the invariant magnitude remains essentially constant over the measured 19 GHz RF bandwidth.*

Ratios of the measured transmission coefficients eliminate multiplicative gains and phase delays associated with the external ports. The injection ratios are $\rho_1 = s_{32}/s_{31}$ and $\rho_2 = s_{41}/s_{42}$, while the invariant defined in Appendix D is:

$$\Pi^2 = \frac{s_{32}s_{41}}{s_{31}s_{42}} \quad ; \quad |\Pi| = \sqrt{\rho_1\rho_2} \quad ; \quad \arg(\Pi) = \xi$$

Its magnitude characterises the intrinsic coupling strength, while its phase directly measures the common cross-path phase bias.

Figure 11 shows the measured injection ratios and their geometric mean over the available 19 GHz RF bandwidth. The individual ratios exhibit modest complementary variations, attributable principally to unequal electro-optic transfer functions in the MZM paths but are nearly frequency independent around the intended $10\ \mathrm{GHz}$ operating point. Their small imbalance could be compensated by adjusting the relative optical powers. The geometric mean $\Pi$, however, remains essentially constant over the measured bandwidth.

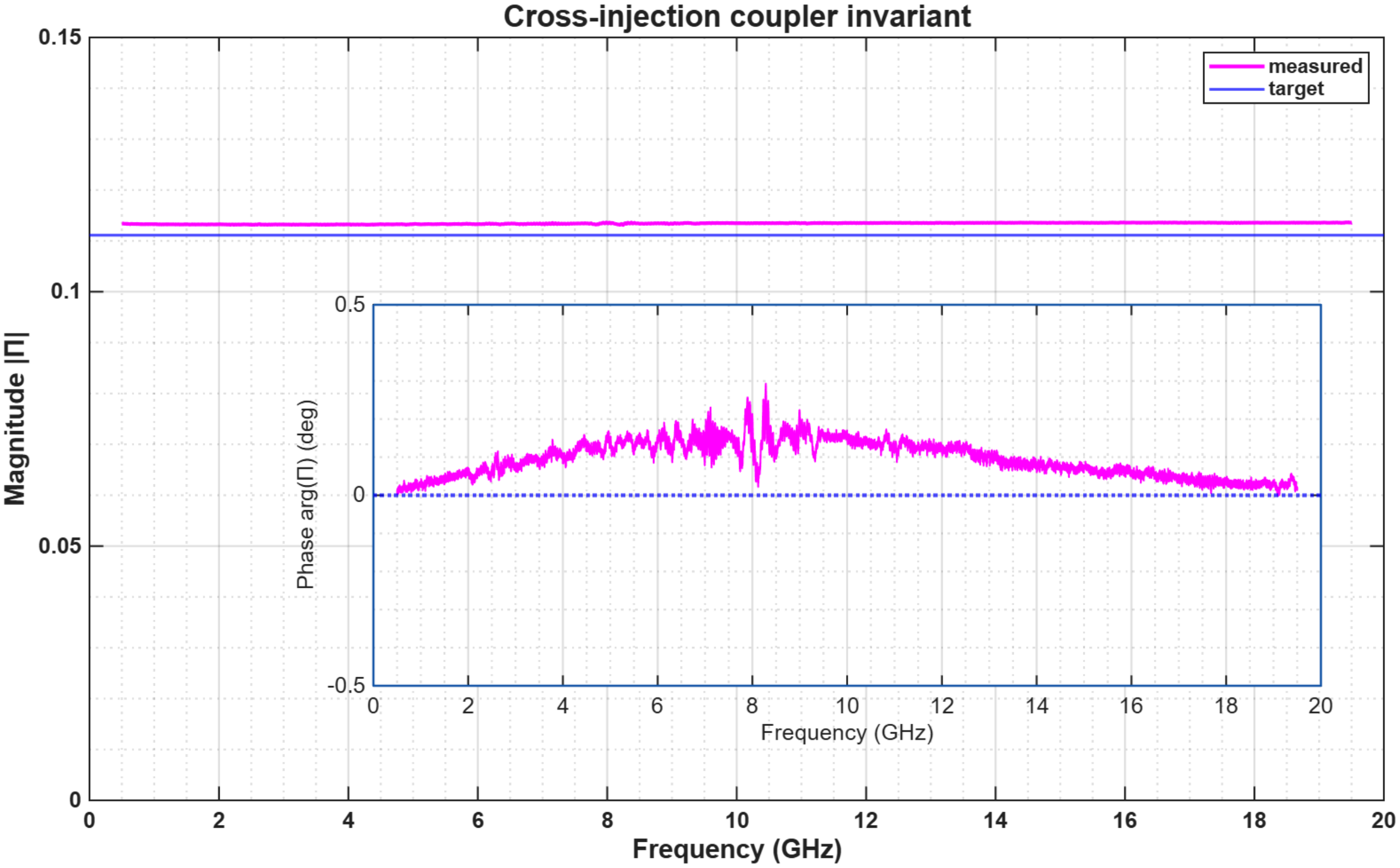

*Figure 12. Measured coupling invariant of the RF-photonic cross-injection coupler over the available RF bandwidth. The magnitude $|\Pi|$ remains close to the design value $1/9$. The inset shows the residual phase $arg(\Pi) = \xi$, which remains close to zero, demonstrating negligible common cross-path phase bias.*

Figure 12 shows the measured coupling invariant. Its magnitude remains close to the design value $1/9$, while the residual phase $\arg(\Pi) = \xi$ remains close to zero over the measurement bandwidth. The coupler therefore provides stable intrinsic coupling and negligible common cross-path phase bias to measurement accuracy.

The optical-power and RF measurements therefore support the use of the fused-fibre coupler in the proposed $\mathcal{O}_{2,2}$ architecture. Cross-injection is introduced within the existing photonic paths, avoiding an additional microwave coupling network and incurring less than $0.15\ \mathrm{dB}$ optical excess loss. This is advantageous where RF loop-gain margin is limited.

# 7. Nonlinear Numerical Validation

## 7.1. Simulation model and parameters

The mode-selection and phase-noise predictions of the reduced analytical theory are tested using nonlinear time-domain simulations based on the complex-envelope model of Appendix A, implemented in Simulink™. Unlike the phase-only description, this model retains amplitude dynamics and gain saturation, allowing oscillation to develop from stochastic fluctuations. The resulting simulations therefore test whether the analytical predictions persist in the established nonlinear oscillation regime.

All simulations are initiated from small stochastic fluctuations. Since the principal interest is in established oscillation, the reported spectra are calculated after the initial build-up transient has decayed, except where transient behaviour is explicitly examined.

The large-signal gain is represented by the describing function of a hard-limiting amplifier [9]. For the $\mathcal{O}_{2,2}$ architecture, each component oscillator contains an independent nominally identical sustaining amplifier. The established locked state occupies both component oscillators with comparable amplitudes, so no additional common-amplitude constraint is imposed.

The $\mathcal{O}_{2,2}$ simulation follows Figure 1, with stochastic fluctuations initiating oscillation and power-law phase-fluctuation sources generating the phase-noise spectra. The principal complex-envelope subsystem blocks are described in reference [9], and the simulation parameters are summarised in Table 4.

| | |
|---|---|
| $\tau_D = 24.9\ \mu s$ | *Common delay time* |
| $\tau_d = 1\ \mu s$ | *Differential delay time* |
| $\tau_R = 0.1\ \mu s$ | *Resonator on-resonance group delay* |
| $\tau_G = \tau_D + \tau_R = 25\ \mu s$ | *Common round trip group delay time* |
| $\tau_1 = \tau_G + \tau_d/2 = 25.5\ \mu s$ | *Longer delay time* |
| $\tau_2 = \tau_G - \tau_d/2 = 24.5\ \mu s$ | *Shorter delay time* |
| $FSR = 1/\tau_G = 40\ kHz$ | *Regular frequency grid interval* |
| $\Delta f = 1/\pi\tau_R = 3.18\ MHz$ | *Resonator bandwidth* |
| $\rho = 0.125$ | *Injection ratio* |

*Table 4 Principal simulation parameter values*

Three architectures are compared under closely matched conditions: $\mathcal{O}_{1,1}$ , $\mathcal{O}_{1,2}$ and $\mathcal{O}_{2,2}$. The $\mathcal{O}_{1,1}$ reference uses $\tau_G = 25\ \mu s$, while the other architectures use $\tau_1 = 25.5\ \mu s$ and $\tau_2 = 24.5\ \mu s$. Equal weighting is adopted for $O_{1,2}$, giving exact transversal-filter zeros and favouring its sidemode-suppression performance. For comparison with the single-output architectures, the two component outputs of the $\mathcal{O}_{2,2}$ oscillator are coherently combined with equal real weights. The individual component outputs are additionally retained for direct comparison with the phase-noise theory of Section 5.

## 7.2. $\mathcal{O}_{1,1}$: single-delay reference oscillator

The $\mathcal{O}_{1,1}$ reference oscillator (Figure 13(a)) develops a dominant longitudinal mode from stochastic fluctuations, with neighbouring delay-line modes remaining visible within the RF-filter passband. The established spectrum exhibits approximately $69\ \mathrm{dB}$ sidemode suppression, with dominant sidemodes separated by the delay-line FSR. The initial transient lasts approximately $200\,\mathrm{ms}$, the longest of the three architectures. Its phase-noise spectrum (Figure 14(a)) provides the reference for subsequent comparisons.

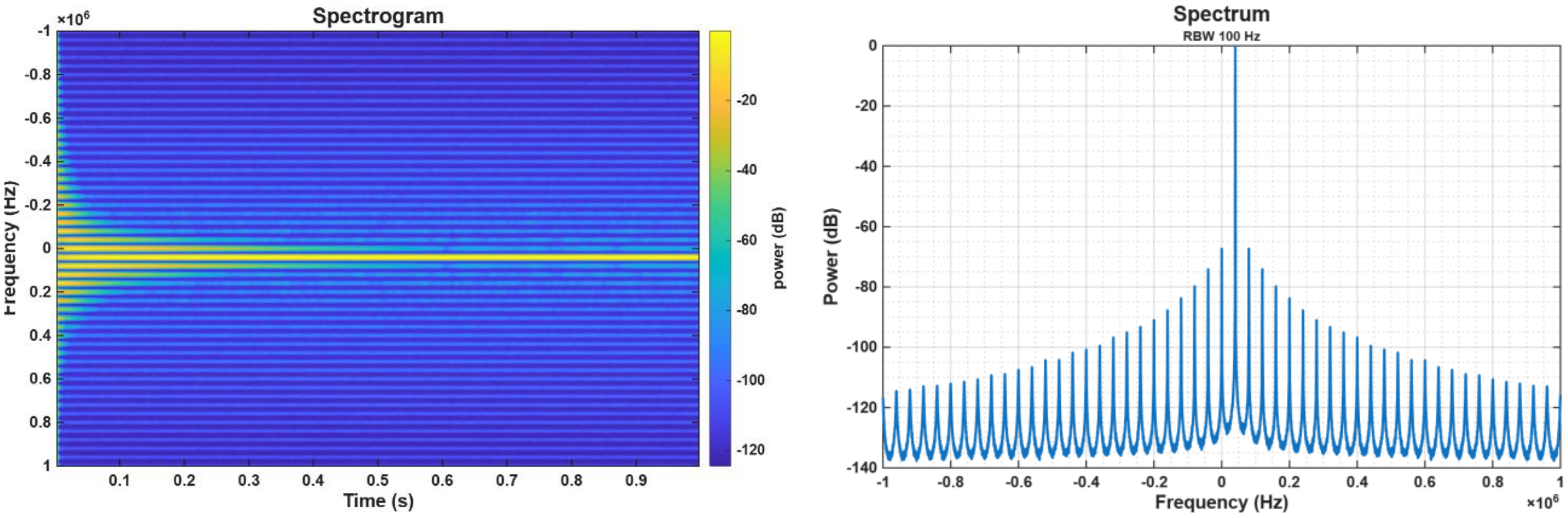

(a) Single-delay single-oscillator $\mathcal{O}_{1,1}$

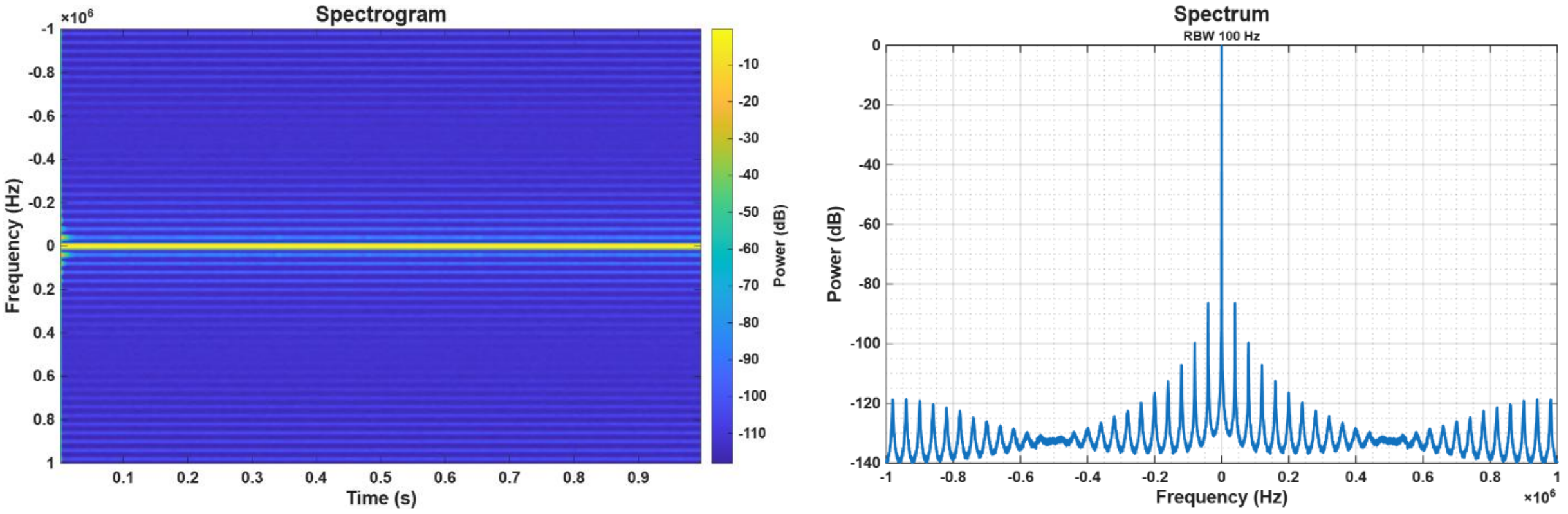

(b) Dual-delay single-oscillator $\mathcal{O}_{1,2}$

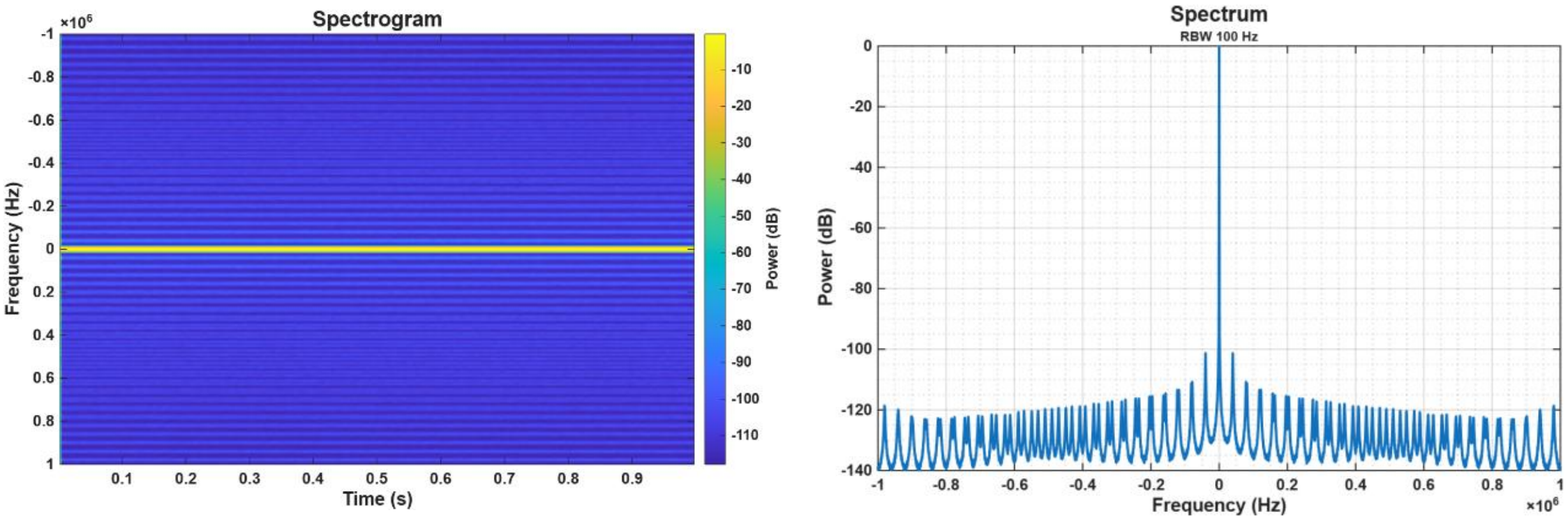

(c) Cross-injection dual-delay dual-oscillator $\mathcal{O}_{2,2}$

*Figure 13. Simulated evolution from stochastic fluctuations to established oscillation for (a) $\mathcal{O}_{1,1}$, (b) equal-weight $\mathcal{O}_{1,2}$, and (c) $\mathcal{O}_{2,2}$. Initial transients estimated from the time-domain data are approximately $200$, $20$ and $2\,ms$, respectively. The dark band at $500\,kHz$ in (b) is the first zero of the two-tap transversal-filter response. The coherently combined $O_{2,2}$ output exhibits the strongest sidemode suppression.*

## 7.3. $\mathcal{O}_{1,2}$: dual-delay single oscillator

For $\mathcal{O}_{1,2}$, multimode oscillation initiated by stochastic fluctuations evolves to a dominant single-mode state with an initial transient of approximately $20 \text{ ms}$, estimated from the time-domain data. Equal weighting produces an exact zero in the two-tap transversal-filter response at $500 \text{ kHz}$, visible as a dark band in Figure 13(b). The established spectrum exhibits approximately $86 \text{ dB}$ suppression of the dominant adjacent sidemodes. This represents a favourable mode-selection condition for $\mathcal{O}_{1,2}$: equal weighting provides the deepest transversal-filter zeros, while the similar long delays preserve an effective delay comparable with the $\mathcal{O}_{1,1}$ reference.

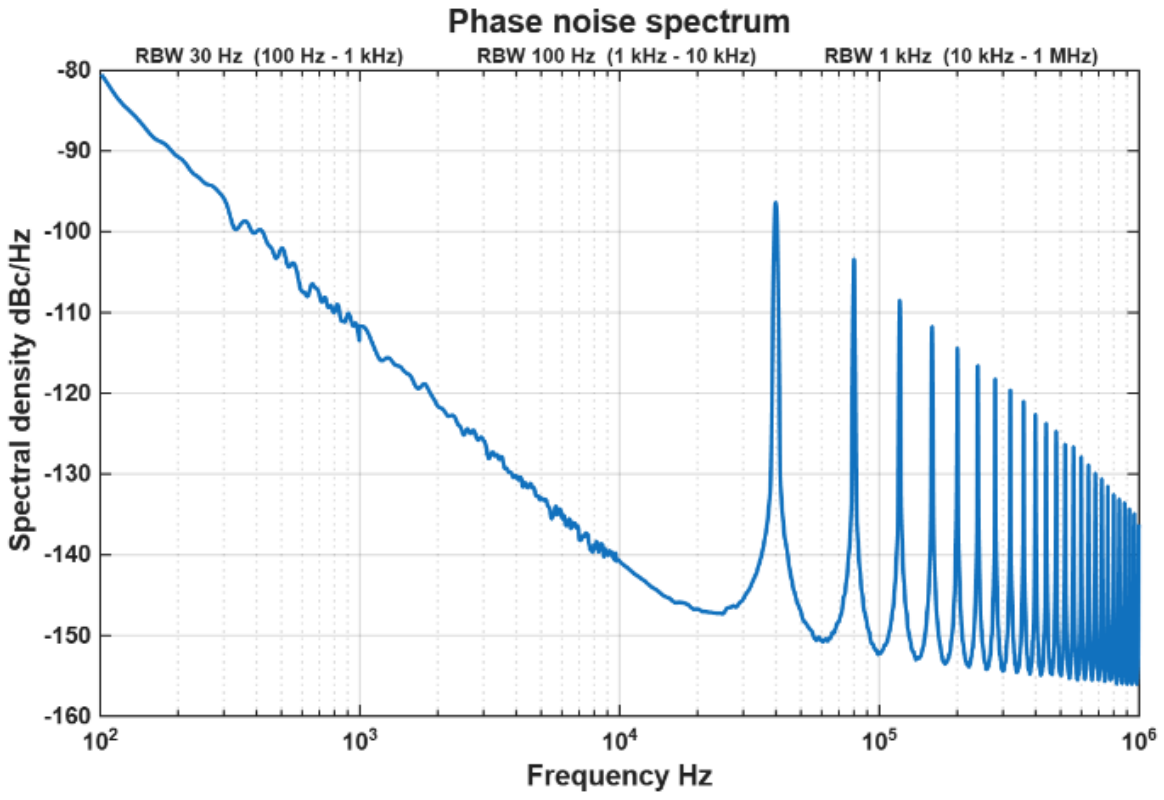

(a) Single-delay single oscillator $\mathcal{O}_{1,1}$

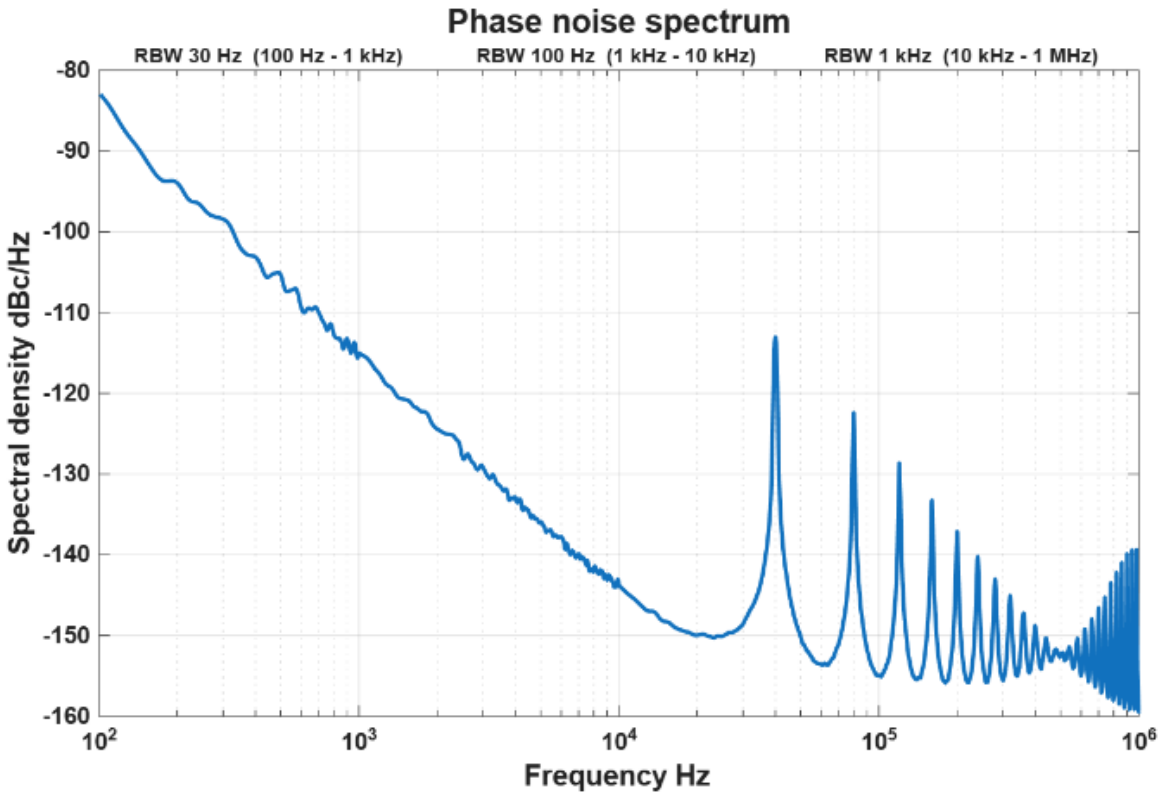

(b) Dual-delay single-oscillator $\mathcal{O}_{1,2}$

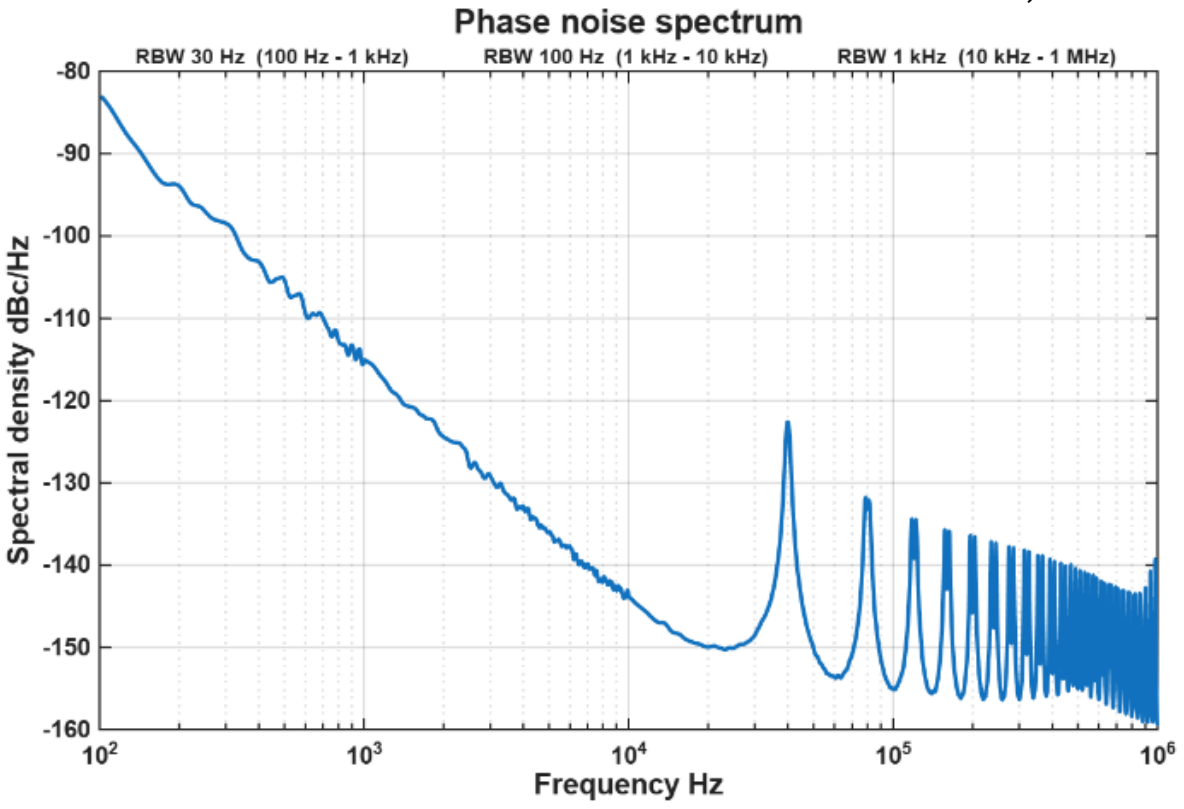

(c) Cross-injection dual-delay dual-oscillator $\mathcal{O}_{2,2}$

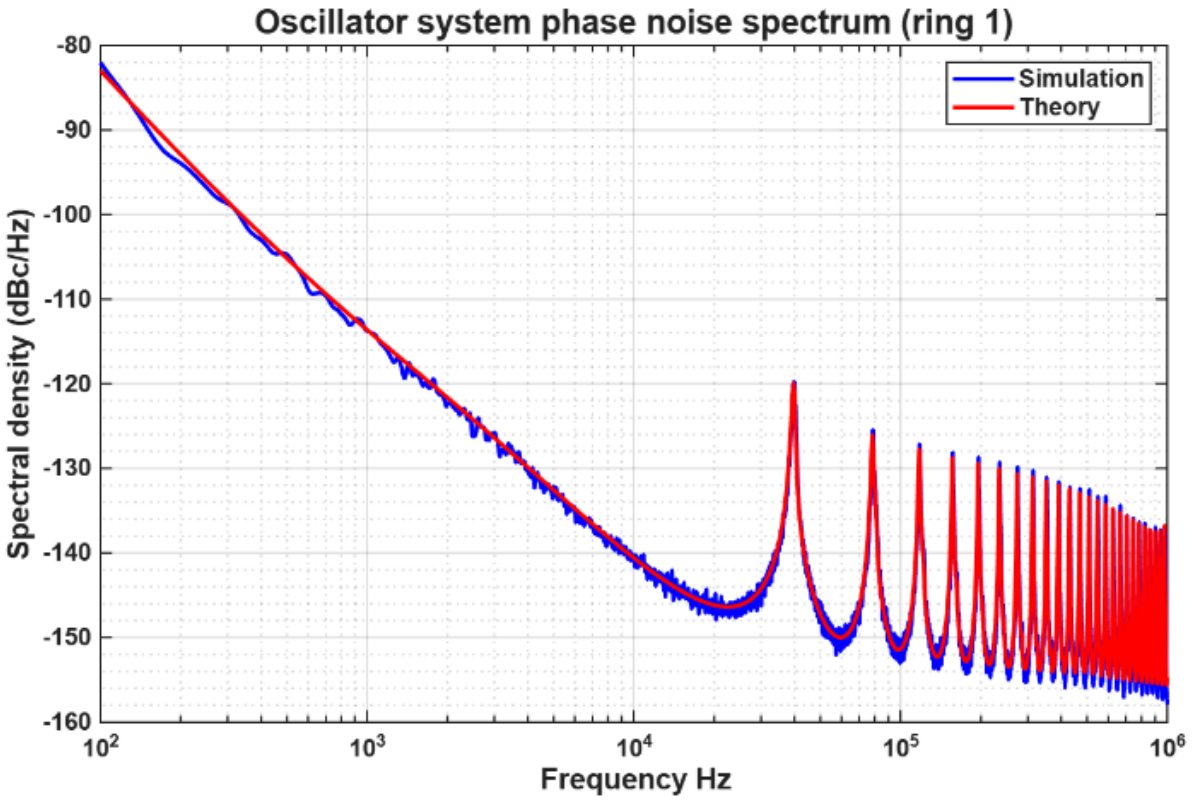

(d) Component oscillator of (c)

Figure 14. *Simulated phase-noise spectra for (a) $\mathcal{O}_{1,1}$, (b) equal-weight $\mathcal{O}_{1,2}$, and (c) $\mathcal{O}_{2,2}$, using the common parameters of Table 4. Under these similar-delay conditions, the $\mathcal{O}_{1,2}$ output and individual $\mathcal{O}_{2,2}$ component outputs exhibit near-carrier phase noise approximately $3 \text{ dB}$ below the $\mathcal{O}_{1,1}$ reference. (d) Comparison of the analytical phase-noise prediction with the nonlinear simulation for one $\mathcal{O}_{2,2}$ component oscillator.*

## 7.4. $\mathcal{O}_{2,2}$: cross-injection dual oscillator

The $\mathcal{O}_{2,2}$ cross-injection dual oscillator (Figure 13(c)) establishes a dominant oscillation mode with an initial transient of approximately $2 \text{ ms}$, estimated from the time-domain data. Although too short to resolve reliably on the spectrogram timescale, this is approximately one order of magnitude shorter than for $\mathcal{O}_{1,2}$ and two orders shorter than for $\mathcal{O}_{1,1}$. The established spectrum exhibits the strongest sidemode suppression, approaching $101 \text{ dB}$ for the dominant adjacent sidemodes.

The coherently combined output emphasises oscillation components supported with the appropriate relative phase by both component oscillators, making the Vernier mode-selection structure more apparent than in either individual spectrum. The strong sidemode suppression is consistent with the requirement that a candidate oscillation frequency lie within the narrow locking ranges of both active resonators.

## 7.5. Comparative performance

Figure 14 compares the near-carrier phase-noise spectra of the three architectures. Under the controlled similar-delay conditions, both the equal-weight $\mathcal{O}_{1,2}$ oscillator and the individual component outputs of $\mathcal{O}_{2,2}$ approach levels approximately $3$ dB below the $\mathcal{O}_{1,1}$ reference. For $\mathcal{O}_{2,2}$, this agrees with the analytical prediction of Section 5 and Appendix C.

The similar near-carrier performance arises through different mechanisms. In $\mathcal{O}_{1,2}$, equal weighting combines two uncorrelated internal phase-fluctuation contributions. In $\mathcal{O}_{2,2}$, the mutually locked component oscillators respond collectively to the sum of their independent internal fluctuations with an effective delay approximately equal to $\tau_1 + \tau_2$. The favourable $\mathcal{O}_{1,2}$ result is specific to the similar-delay, equal-weight conditions adopted here; conventional disparate-delay implementations exhibit the phase-noise/sidemode-suppression trade-off discussed in Section 4.3.

The principal numerical results are summarised in Table 5. Under the controlled conditions considered, $\mathcal{O}_{2,2}$ combines near-carrier phase-noise performance comparable with that of the favourable $\mathcal{O}_{1,2}$ comparator with substantially stronger sidemode suppression and faster establishment of the selected oscillation mode. Its principal advantage is therefore Vernier mode localisation without sacrificing phase noise performance.

| Metric | $\mathcal{O}_{1,1}$ | $\mathcal{O}_{1,2}$ | $\mathcal{O}_{2,2}$ |
| --- | --- | --- | --- |
| Initial transient duration | $\sim 200$ ms | $\sim 20$ ms | $\sim 2$ ms |
| SMSR | $\sim 69$ dB | $\sim 86$ dB | $\sim 100$ dB |
| Near-carrier phase noise relative to $\mathcal{O}_{1,1}$ | $0$ dB | $-3$ dB | $-3$ dB |

*Table 5 Comparison of the simulated mode-establishment, sidemode-suppression and near-carrier phase-noise performance of the three oscillator architectures under the controlled parameter conditions of Table 4. The $\mathcal{O}_{1,2}$ results correspond to the equal-weight similar-delay configuration used for comparison; they are not representative of the strongly disparate-delay configuration commonly employed in conventional dual-loop OEOs.*

# 8. Summary & Conclusions

A cross-injection dual oscillator employing two similar but distinct long delays has been analysed as an $\mathcal{O}_{2,2}$ ring of mutually coupled active resonators. Unlike the $\mathcal{O}_{1,2}$ dual-delay single oscillator, which contains one oscillator state with passive delayed feedback, the $\mathcal{O}_{2,2}$ architecture retains two independently sustained oscillator states. Their narrow active-resonator combs provide Vernier mode localisation through mutual locking of selected near-coincident resonance pairs, enabling strong mode selection while retaining both long delays.

A reduced phase-only model gives the exact equilibrium condition, weak-injection locking range and locked frequency, while a linearized phase-noise model identifies the contributions of the component active resonators and outer-ring resonance. For similar delays and uncorrelated internal phase fluctuations, the mutually locked $\mathcal{O}_{2,2}$ outputs exhibit approximately $3$ dB lower near-carrier phase noise than the $\mathcal{O}_{1,1}$ reference. Nonlinear complex-envelope simulations confirm this prediction and demonstrate stronger sidemode suppression and faster mode establishment. Under the controlled conditions considered, the coherently combined $\mathcal{O}_{2,2}$ output approaches $101\ \mathrm{dB}$ sidemode suppression, with an initial transient of approximately $2\ \mathrm{ms}$, compared with $69\ \mathrm{dB}$ and $200\ \mathrm{ms}$ for $O_{1,1}$.

Practical implementation requires close resonance coincidence and control of common cross-path phase bias. A proposed RF-photonic architecture addresses these requirements through a shared long-fibre delay, a stabilised short differential fibre section and a reciprocal fused-fibre cross-injection coupler. Four-port measurements demonstrate a coupling invariant within approximately $1\%$ of the design value $1/9$, optical excess loss below $0.15\ \mathrm{dB}$, and negligible common cross-path phase bias over the measured $19$ GHz RF bandwidth. Together, the analytical, numerical and subsystem measurements establish a physically grounded route towards implementing the $\mathcal{O}_{2,2}$ cross-injection dual oscillator.

# Appendix A. Complex-envelope and phase-model foundations

The complex-envelope and reduced phase models of an injection-locked time-delay oscillator have been developed in detail in references [8–10]. Only the results required for the active-resonator and cross-injection analyses of the present work are summarised here. The complex-envelope formulation establishes the nonlinear model used for numerical validation, while its reduced phase description provides the injection-induced phase response, locking interval and stable equilibrium branch used throughout the main text.

## 1. Complex envelope model

Let $u$ and $\bar{v}$ denote the complex envelopes immediately after and before the injection point, respectively, with injected envelope $w$. The regenerated envelope $\bar{v}$ is obtained from $v$ through the saturated gain $\kappa(|v|)$ and loop phase $\phi_v$. The complex-envelope model is:

$$u = \bar{v} + w \quad ; \quad \bar{v} = e^{i\phi_v}\kappa(|v|)v \quad ; \quad \tau_R \frac{dv}{dt} + v = D_{\tau_D} u$$

*Equation 41*

where $\tau_R$ is the on-resonance group delay of the bandpass filter, $\tau_D$ is the feedback delay, and $D_{\tau_D} f(t) = f(t - \tau_D)$.

The saturated gain $\kappa(|v|)$ may represent any phase-invariant amplitude-limiting mechanism with a stable equilibrium amplitude; describing functions for hard-limiting RF amplifiers and Mach–Zehnder-modulator saturation are given in references [9,10].

Consolidating the relationships of Equation 41 yields a delay-differential equation:

$$\tau_R \frac{dv}{dt} + v = D_{\tau_D}\left(\kappa(|v|)e^{i\phi_v}v + w\right)$$

*Equation 42*

For variations slow compared with the RF-filter bandwidth, the principal phase effect of the bandpass filter is an additional delay $\tau_R$, giving an effective round-trip delay $\tau_G = \tau_D + \tau_R$.

## 2. Reduced phase-only model

For an established oscillation whose amplitude varies negligibly on the timescale of the phase dynamics, the injected and regenerated complex envelopes may be written in normalised phasor form as:

$$re^{i\psi} = 1 + \rho e^{i\theta}$$

where $\rho$ is the injection ratio, $\theta$ is the phase of the injected signal relative to the regenerated oscillation, and $\psi$ is the resulting injection-induced phase shift. Hence:

$$\psi(\theta;\rho) = \tan^{-1}(\rho \sin\theta/(1 + \rho\cos\theta))$$

where the arctangent is understood in the four-quadrant sense. The corresponding amplitude factor $r$ is absorbed by the saturated gain and is not required in the reduced phase description.

Under the Leeson approximation [14,15], the bandpass-filter complex-envelope equation is reduced to the corresponding phase equation. The resulting injection-locked delay oscillator is described by:

$$\tau_R \frac{d\theta_v}{dt} + \theta_v = D_{\tau_D}[\phi_v + \psi(\theta_w - \theta_v;\rho) + \theta_v] \pmod{2\pi}$$

For phase variations slow on the scale of the RF-filter response, the filter group delay may instead be incorporated into the effective round-trip delay $\tau_G = \tau_D + \tau_R$, giving:

$$\theta_v = D_{\tau_G}[\phi_v + \psi(\theta_w - \theta_v;\rho) + \theta_v] \pmod{2\pi}$$

The finite-bandwidth delay-differential form is retained for the phase-noise analysis, whereas the delay-difference form provides the equilibrium and locking relations used in the main text.

## Equilibrium solutions

For a locked equilibrium, the phase difference $\theta = \theta_w - \theta_v$ is constant, $\theta = \vartheta$, and the normalised detuning is $\chi = (\omega - \omega_0)\tau_G$. Solving the equilibrium phase relation on the principal arcsine branch gives:

$$\vartheta = \chi + \sin^{-1}(\sin(\chi)/\rho)$$

For $0 < \rho < 1$, equilibrium solutions exist over:

$$|\chi| \leq \sin^{-1}(\rho)$$

Linearization about an equilibrium gives the stability condition:

$$\left.\frac{d\psi}{d\theta}\right|_{\vartheta} = \frac{\rho\cos\vartheta + \rho^2}{1 + 2\rho\cos\vartheta + \rho^2} > 0$$

corresponding to the stable phase branch

$$-\frac{\pi}{2} - \sin^{-1}\rho < \vartheta < \frac{\pi}{2} + \sin^{-1}\rho$$

with the endpoints representing marginal limiting states. These are the inverse phase response, locking interval and stable equilibrium branch used in Section 4.2.

# Appendix B. Cross-injection equilibrium & locking derivations

## Cross-injection dual oscillator locking range

For weak injection, $\rho_1, \rho_2 \ll 1$, the exact equilibrium condition of Equation 15 may be expanded using $\psi(\theta;\rho) \simeq \rho\sin\theta$. This gives:

$$(\omega_2 - \omega_1)\sqrt{\tau_1\tau_2} = A\sin(\vartheta_0) + B\cos(\vartheta_0)$$

where:

$$A = \left(\sqrt{\frac{\tau_2}{\tau_1}}\rho_1 + \sqrt{\frac{\tau_1}{\tau_2}}\rho_2\right)\cos(\xi) \quad ; \quad B = \left(\sqrt{\frac{\tau_2}{\tau_1}}\rho_1 - \sqrt{\frac{\tau_1}{\tau_2}}\rho_2\right)\sin(\xi)$$

Writing:

$$A \sin(\vartheta_0) + B \cos(\vartheta_0) = R \sin(\vartheta_0 + \zeta)$$

gives:

$$R = \sqrt{\left(\frac{\tau_2}{\tau_1}\rho_1^2 + \frac{\tau_1}{\tau_2}\rho_2^2\right) + 2\rho_1\rho_2 \cos(2\xi)}$$

and:

$$\tan(\zeta) = \left(\frac{\tau_2\rho_1 - \tau_1\rho_2}{\tau_2\rho_1 + \tau_1\rho_2}\right)\tan(\xi)$$

Hence:

$$(\omega_2 - \omega_1)\sqrt{\tau_1\tau_2} = R \sin(\vartheta_0 + \zeta)$$

The amplitude-phase form therefore yields Equation 16, Equation 17, Equation 18.

# Appendix C. Phase-noise derivation and degenerate limits

## Phase noise analysis

For small perturbations about a locked equilibrium, the injection-induced phase shift may be linearized as:

$$\delta\psi_j = \eta_j \delta\theta_j \quad ; \quad \eta_j = \left.\frac{d\psi}{d\theta}\right|_{\vartheta_j} = \frac{\rho \cos(\vartheta_j) + \rho^2}{1 + 2\rho \cos(\vartheta_j) + \rho^2}$$

In the frequency domain, define:

$$\mathcal{D}_j(\omega) = H_j(\omega) \exp\left(-i\omega\tau_{D_j}\right) \quad ; \quad H_j(\omega) = 1/\left(1 + i\omega\tau_{R_j}\right)$$

where $D_j$ describes propagation through the delay line and RF bandpass filter of component oscillator $j$. Linearization of the coupled phase equations then gives:

$$[\boldsymbol{I} - \boldsymbol{\mathcal{D}}\boldsymbol{\mathcal{C}}]\, \delta\boldsymbol{\theta} = \boldsymbol{\mathcal{D}}\, \delta\boldsymbol{\phi}$$

where:

$$\boldsymbol{\mathcal{D}} = \begin{bmatrix} \mathcal{D}_1 & 0 \\ 0 & \mathcal{D}_2 \end{bmatrix} \quad ; \quad \boldsymbol{\mathcal{C}} = \begin{bmatrix} 1 - \eta_1 & \eta_1 \\ \eta_2 & 1 - \eta_2 \end{bmatrix} \quad ; \quad \delta\boldsymbol{\theta} = \begin{bmatrix} \widehat{\delta\theta_1} \\ \widehat{\delta\theta_2} \end{bmatrix} \quad ; \quad \delta\boldsymbol{\phi} = \begin{bmatrix} \widehat{\delta\phi_1} \\ \widehat{\delta\phi_2} \end{bmatrix}$$

and accents denote Fourier-transformed fluctuations.

Introduce:

$$\mathcal{H}_1 = \frac{\mathcal{D}_1}{1 - (1 - \eta_1)\mathcal{D}_1} \quad ; \quad \mathcal{H}_2 = \frac{\mathcal{D}_2}{(1 - (1 - \eta_2)\mathcal{D}_2)}$$

$$\mathcal{D}_0 = 1 - (1 - \eta_1)\mathcal{D}_1 - (1 - \eta_2)\mathcal{D}_2 + \det(\boldsymbol{\mathcal{C}})\, \mathcal{D}_1\mathcal{D}_2$$

Then solving the linear system yields:

$$\delta\boldsymbol{\theta} = \boldsymbol{L}\, \delta\boldsymbol{\phi}$$

with:

$$\boldsymbol{L} = \frac{1}{1 - \eta_1\mathcal{H}_1\eta_2\mathcal{H}_2} \begin{bmatrix} \mathcal{H}_1 & \eta_1\mathcal{H}_1\mathcal{H}_2 \\ \eta_2\mathcal{H}_2\mathcal{H}_1 & \mathcal{H}_2 \end{bmatrix}$$

*Equation 43*

## Power spectral density matrix

For stochastic internal phase fluctuations, the output spectral-density matrix follows from the transfer matrix of Equation 43 as $\boldsymbol{S}_{\boldsymbol{\theta}} = \boldsymbol{L}\boldsymbol{S}_{\boldsymbol{\phi}}\boldsymbol{L}^{\dagger}$, reproducing Equation 34. The diagonal elements give the individual output phase-noise densities and the off-diagonal elements their cross-spectral densities. For uncorrelated internal fluctuations, $\boldsymbol{S}_{\boldsymbol{\phi}}$ is diagonal and the individual output spectra reduce to Equation 35. The full matrix is nevertheless required when the measured output combines the two oscillator signals, because mutual coupling correlates their output phase fluctuations.

## Dual-delay single-oscillator limit

For the rank-one $\mathcal{O}_{1,2}$ reduction $\eta_1 + \eta_2 = 1$, the single oscillator output is the weighted combination of the two delayed contributions. Its phase fluctuation is therefore:

$$\widehat{\delta\theta}_0 = \frac{\eta_2 \mathcal{D}_1 \widehat{\delta\phi}_1 + \eta_1 \mathcal{D}_2 \widehat{\delta\phi}_2}{1 - \eta_2 \mathcal{D}_1 - \eta_1 \mathcal{D}_2}$$

In the near-carrier limit this reduces to:

$$\widehat{\delta\theta} = \frac{\eta_2 \widehat{\delta\phi}_1 + \eta_1 \widehat{\delta\phi}_2}{i\omega {\tau_G}_0} \quad ; \quad {\tau_G}_0 = \eta_2 {\tau_G}_1 + \eta_1 {\tau_G}_2$$

For uncorrelated internal phase fluctuations

$$S_{\theta_0\theta_0} \simeq \left(\eta_2^2 S_{\phi_1\phi_1} + \eta_1^2 S_{\phi_2\phi_2}\right) / \omega^2 \tau_{G_0}^2$$

*Equation 44*

For equal weighting, $\eta_1 = \eta_2 = 1/2$, approximately equal delays and equal uncorrelated intrinsic phase-noise densities, Equation 44 gives a factor-of-two reduction in near-carrier phase-noise spectral density, corresponding to $3\ \mathrm{dB}$, relative to a comparable $\mathcal{O}_{1,1}$ oscillator. This favourable result applies to the similar-delay conditions of Section 7; disparate-delay $\mathcal{O}_{1,2}$ implementations exhibit the trade-off discussed in Section 4.3. For identical delay paths, $\mathcal{D}_1 = \mathcal{D}_2$, the expression reduces to the conventional $O_{1,1}$ result.

# Appendix D. Coupler canonical form & architectural reduction

The four-port cross-injection coupler is represented by a complex $2 \times 2$ transmission matrix $\boldsymbol{K}$. Independent complex gains and delays associated with its input and output ports may be absorbed into the corresponding oscillator-loop parameters. Consequently, matrices related by:

$$\boldsymbol{K} = \boldsymbol{\Delta}_L \boldsymbol{Q} \boldsymbol{\Delta}_R$$

Equation 45

where $\boldsymbol{\Delta}_L$ and $\boldsymbol{\Delta}_R$ are non-singular diagonal matrices, have the same intrinsic coupling properties. A convenient canonical representation $\boldsymbol{Q}$ may therefore be chosen.

## Injection representation

Left normalisation gives the injection representation:

$$\mathbf{Q}_\rho = \begin{bmatrix} 1 & \rho_1 \exp(i\xi_1) \\ \rho_2 \exp(i\xi_2) & 1 \end{bmatrix}$$

Equation 46

where:

$$\rho_1 = |\kappa_{12}|/|\kappa_{11}| \quad ; \quad \rho_2 = |\kappa_{21}|/|\kappa_{22}|$$

$$\xi_1 = \arg(\kappa_{12}/\kappa_{11}) \quad ; \quad \xi_2 = \arg(\kappa_{21}/\kappa_{22})$$

$\rho_1$, $\rho_2$ are the injection ratios and $\xi_1$, $\xi_2$ their corresponding cross-path phase biases. The injection ratios are invariant to multiplicative imbalance at the output ports. The symmetric ideal used in the main text has $\rho_1 = \rho_2 = \rho$ and $\xi_1 = \xi_2 = 0$.

## Splitting representation

Right normalisation analogously gives the splitting representation:

$$\mathbf{Q}_\sigma = \begin{bmatrix} 1 & \sigma_1 \exp(i\zeta_1) \\ \sigma_2 \exp(i\zeta_2) & 1 \end{bmatrix}$$

where:

$$\sigma_1 = |\kappa_{21}|/|\kappa_{11}| \quad ; \quad \sigma_2 = |\kappa_{12}|/|\kappa_{22}|$$

$$\zeta_1 = \arg(\kappa_{21}/\kappa_{11}) \quad ; \quad \zeta_2 = \arg(\kappa_{12}/\kappa_{22})$$

These quantities are insensitive to multiplicative imbalance confined to the input ports.

## Weight representation

The normalised weight representation used in Figures 1–4 follows from $\eta_j = \rho_j/(1 + \rho_j)$:

$$\mathbf{Q}_{\boldsymbol{\eta}} = \begin{bmatrix} (1 - \eta_1) & \eta_1 \exp(i\xi_1) \\ \eta_2 \exp(i\xi_2) & (1 - \eta_2) \end{bmatrix}$$

Its determinant vanishes when:

$$\eta_1 + \eta_2 = 1 \quad ; \quad \xi_1 + \xi_2 = 0 \bmod 2\pi$$

Equation 47

Under these conditions, the matrix has rank one and factors into weighted combination followed by replication, reducing $\mathcal{O}_{2,2}$ to the one-dimensional $\mathcal{O}_{1,2}$ architecture of Section 2.4.

## Cross-injection coupler invariant

Let:

$$\Pi^2 = \frac{\kappa_{12}\kappa_{21}}{\kappa_{11}\kappa_{22}}$$

Under independent input- and output-port normalisation, $\kappa'_{ij} = l_i \kappa_{ij} r_j$, all four multiplicative factors cancel between numerator and denominator. Hence $\Pi^2$ is invariant and characterises the intrinsic non-diagonal coupling independently of external port gains and phase delays.

The invariant extracted from scattering matrix parameters $s_{ij}$ is given by:

$$\Pi^2 = \frac{s_{32}s_{41}}{s_{31}s_{42}}$$

Equation 48

Here, the coupler output ports are indexed as 3 and 4, consistent with scattering-matrix conventions. The ratio cancels independent multiplicative factors associated with all four external ports, thereby de-embedding the intrinsic coupling invariant from the measured transmission coefficients.

The canonical representations provide alternative expressions for $\Pi^2$ in terms of their respective parameters.

$$\Pi^2 = \rho_1 \rho_2 \exp\left(i(\xi_1 + \xi_2)\right) = \sigma_1 \sigma_2 \exp\left(i(\zeta_1 + \zeta_2)\right) = \frac{\eta_1 \eta_2}{(1 - \eta_1)(1 - \eta_2)} \exp\left(i(\xi_1 + \xi_2)\right)$$

Equation 49

Hence:

$$|\Pi| = \sqrt{\rho_1 \rho_2} = \sqrt{\sigma_1 \sigma_2} \quad ; \quad \arg(\Pi^2) = \xi_1 + \xi_2 = 2\xi$$

In the injection representation, $\mathrm{tr}(\mathbf{Q}_\rho) = 2$ and $\det(\mathbf{Q}_\rho) = 1 - \Pi^2$. Consequently, the eigenvalues of the canonical coupler are determined entirely by the invariant. They coincide with those of the ideal symmetric matrix:

$$\boldsymbol{P} = \begin{bmatrix} 1 & \rho \\ \rho & 1 \end{bmatrix}$$

when:

$$\rho = |\Pi| = \sqrt{\rho_1 \rho_2} \quad ; \quad \arg(\Pi^2) = 0$$

Unequal injection ratios and differential cross-path phase bias may alter the eigenvectors but leave the eigenvalues unchanged when the invariant is preserved.